\documentclass[pdflatex,sn-nature]{sn-jnl}% Style for submissions to Nature Portfolio journals
\usepackage{graphicx}%
\usepackage{multirow}%
\usepackage{fontawesome5}
\usepackage{amsmath,amssymb,amsfonts}%
\usepackage{amsthm}%
\usepackage{mathrsfs}%
\usepackage[title]{appendix}%
\usepackage{xcolor}%
\usepackage{textcomp}%
\usepackage{manyfoot}%
\usepackage{booktabs}%
\usepackage{hyperref}
\hypersetup{colorlinks=true,urlcolor=magenta}
\usepackage{pdflscape,tabularx,colortbl}
\definecolor{TableOneSection}{HTML}{EDF2F6}
\usepackage{listings}%
\theoremstyle{thmstyleone}%
\theoremstyle{thmstyletwo}%

\theoremstyle{thmstylethree}%
\makeatletter
\newcommand{\authorbreak}{%
  \g@addto@macro\artauthors{\par\let\authorsep\@empty}%
}
\newcommand{\cofirstnote}{%
  \g@addto@macro\auaddress{%
    \par\smallskip
    \textcolor{mycustom}{\textbf{*}}\,Co-first authors, equal contributions. \quad $^\text{\scalebox{0.9}{\faEnvelope[regular]}}$ Corresponding author%
    \vadjust{\vbox to 0pt{%
      \vskip 5pt
      \centering
      \texttt{\{ezacngmpg, changminchen\}@connect.hku.hk, %
        cxie88@gatech.edu, aluo@hku.hk}\par
        \vskip 2pt
        Project page: \url{https://ezacngm.github.io/PANEA/}\par
      \vss
    }}\par
  }%
}
\ifdefined\patchcmd
  \patchcmd{\@maketitle}{\vskip24pt}{\vskip8pt}{}{}
  \patchcmd{\@maketitle}{\vskip24pt}{\vskip10pt}{}{}
\fi
\renewcommand{\@@address}[2][]{%
  \g@addto@macro\auaddress{%
    \small
    \ifnum\value{affn}>0\relax\enspace\fi
    \stepcounter{affn}%
    \xdef\@currentlabel{\theaffn}%
    \jmkLabel{\theaffn}%
    \textsuperscript{#1}\,#2.%
  }%
}
\makeatother
\definecolor{mycustom}{RGB}{54,121,255}
\let\OriginalTitleFont\Titlefont
\renewcommand{\Titlefont}{\OriginalTitleFont\bfseries}
\begin{document}
\newgeometry{top=0.3in}
\title{In-context calibration enables universal motor decoding across individuals, tasks and species}
\author[1,2]{\textbf{Mu Nan}\textcolor{mycustom}{\textbf{*}}}
\author[1,2]{\textbf{Changmin Chen}\textcolor{mycustom}{\textbf{*}}}
\author[3,1,2]{\textbf{Chenghan Xie}\textcolor{mycustom}{\textbf{*}}}
\authorbreak
\author[4]{\textbf{Yujie Sun}}
\author[5]{\textbf{Yiheng Zhang}}
\author[6]{\textbf{Chunfeng Song}}
\authorbreak
\author[1]{\textbf{Michael Häusser}}
\author[2]{\textbf{Zhiguo Zhang}}
\authorbreak
\author[7,4]{\textbf{He Cui}}
\author[1,2]{\textbf{Andrew F. Luo$^\text{\scalebox{0.8}{\faEnvelope[regular]}}$}}

\affil[1]
{\orgname{The University of Hong Kong, Hong Kong, China}}
\affil[2]
{\orgname{Center for Language, Intelligence and Machines, Shenzhen Loop Area Institute, Shenzhen, China}}
\affil[3]
{\orgname{Georgia Institute of Technology, Atlanta, USA}}
\affil[4]
{\orgname{Chinese Institute for Brain Research, Beijing, China}}
\affil[5]
{\orgname{Center for Excellence in Brain Science and Intelligence Technology, Shanghai, China}}
\affil[6]
{\orgname{Shanghai Artificial Intelligence Laboratory, Shanghai, China}}
\affil[7]
{\orgname{Beijing Institute for Brain Research, Chinese Academy of Medical Sciences \& Peking Union Medical College, Beijing, China}}
\cofirstnote
\abstract{Motor decoders translate brain activity into movement, yet recorded neural populations rarely share a fixed correspondence across individuals or remain stable over time. As a result, even large pretrained motor decoders require fine-tuning or new unit embeddings whenever a subject, task or session changes. Here we introduce PANEA, a motor decoder that generalizes to novel brains across species without fine-tuning. By combining in-context estimation with population functional inversion, PANEA adapts to new subjects without any weight updates. Given a few calibration trials pairing neural activity with movement, an in-context estimator infers a functional descriptor independently for each unit or channel. A temporal decoder then performs population functional inversion, combining incoming neural activity with the calibration context to predict continuous movement in a single forward pass. Pretrained solely on macaque motor-execution recordings and simulated trajectories, PANEA transferred directly to unseen macaques, novel effectors and clinical human motor imagery. Across all nine offline velocity benchmarks, it ranked first with ten calibration trials and widened its lead under 75\% channel loss. Crucially, calibration takes under 2\,s, orders of magnitude faster than fine-tuning competing neural decoders. PANEA also generalized to unobserved movement directions and reoriented the output coordinate frame using calibration labels alone. Without explicit supervision, the inferred descriptors combined with linear probing reproduced the directional tuning of actual neural responses across species, while population states aligned macaques and humans in a shared low-dimensional subspace. By replacing parameter optimization with in-context inference, PANEA offers a data-efficient, fine-tuning-free framework for generalizable motor decoding. }

\maketitle
\begin{figure}[p]
\centering
\includegraphics[width=\linewidth,height=0.67\textheight,keepaspectratio]{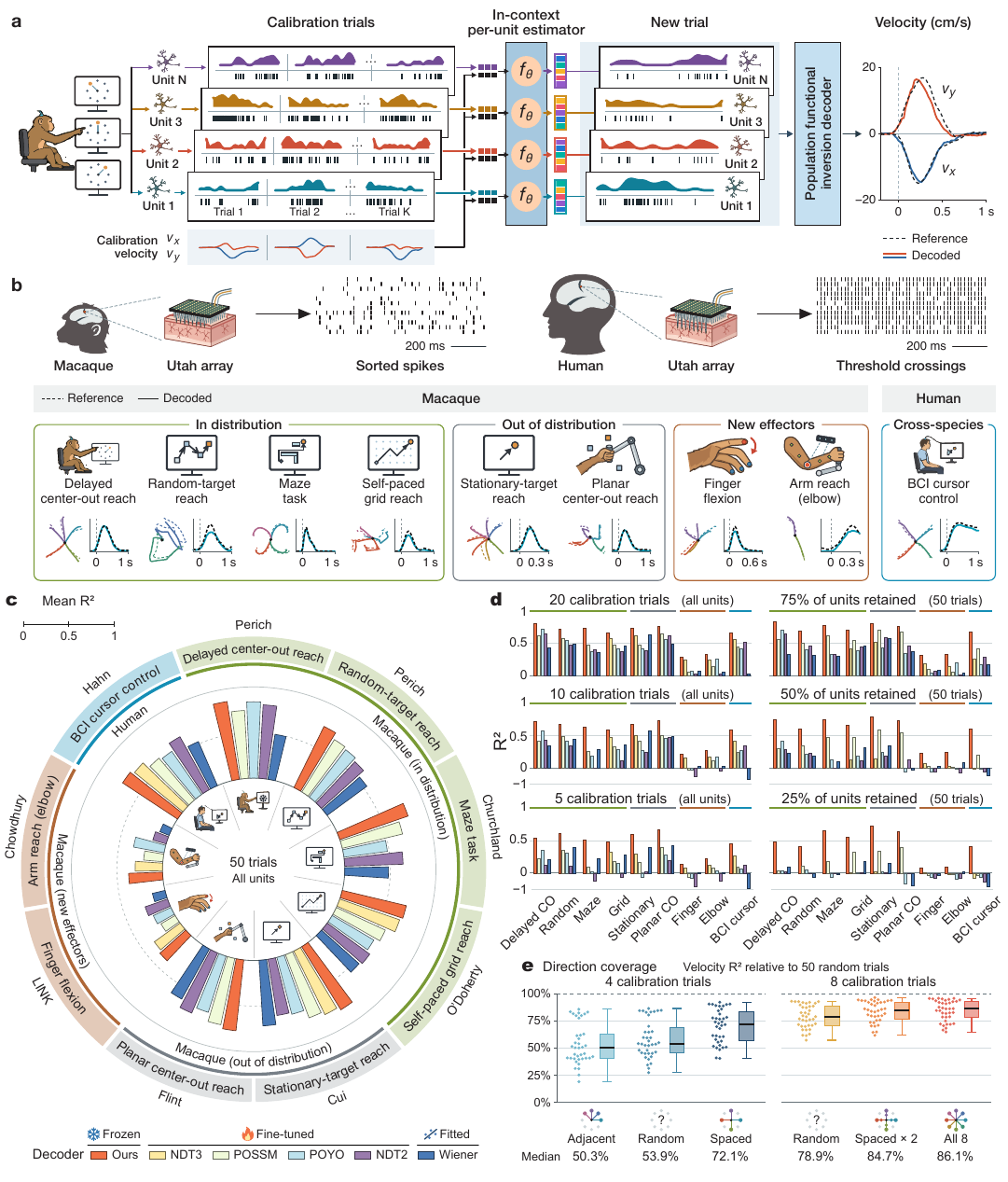}
\caption{\textbf{In-context motor decoding in novel animals and species without fine-tuning.}
\textbf{a}, Overview of PANEA. A shared in-context estimator $f_\theta$ infers each unit's functional signature from $K$ calibration trials pairing neural activity with movement velocity. On a new trial, PANEA integrates each unit's activity with its signature, pools information across units and uses the calibration context to decode velocity. All model parameters remain fixed.
\textbf{b}, Example intracortical recordings from macaques and humans (top) and selected movement trajectories and normalized speed profiles across nine tasks (bottom). In \textbf{a,b}, dashed and solid lines indicate reference and decoded movements, respectively. Velocity was decoded offline.
\textbf{c}, Mean velocity $R^2$ at $K=50$ trials with all available neural inputs for PANEA (Ours), four fine-tuned neural decoders and a ridge-regularized Wiener filter. The dashed circle indicates $R^2=0.5$.
\textbf{d}, All methods are evaluated on novel animals unseen during initial training. Our method uses in-context calibration, while alternative methods are fine-tuned on novel animal data. Mean velocity $R^2$ with fewer calibration trials and all neural inputs (left, $K=20$, $10$ and $5$) or reduced neural inputs at test time (right, 75\%, 50\% and 25\% retained after input calibration at $K=50$). Negative $R^2$ values are logarithmically compressed for visualization. In \textbf{c,d}, NDT3 was omitted from tasks 1--3 and 6 owing to potential overlap with its pretraining data.
\textbf{e}, Effect of directional coverage during calibration on decoding performance at $K=4$ and $8$. Each point represents one recording's mean velocity $R^2$ across 64 calibration draws, expressed as a percentage of its mean $R^2$ with 50 randomly sampled calibration trials. All sampling strategies were evaluated on the same held-out trials, repeated in 38 sessions. Boxes indicate the interquartile range (IQR), horizontal lines and numbers indicate medians, and whiskers extend to the most extreme observations within $1.5\times$ IQR of the box.}
\label{fig1}
\end{figure}

\label{sec1}
Brain-computer interfaces (BCIs) rely on motor decoders to translate neural activity into movement~\cite{wessberg2000real,hochberg2012reach}, yet these decoders cannot directly generalize across subjects, tasks or recording days. The core obstacle is that recorded neural populations lack a fixed correspondence across brains and drift over time, so the same intended movement evokes different activity patterns across individuals and sessions~\cite{gallego2020long,karpowicz2024few,ye2025generalist,pun2024measuring}. Across subjects, electrodes placed in anatomically similar cortical regions sample distinct neurons~\cite{azabou2023unified} whose movement tuning cannot be inferred from physical location alone~\cite{benshaul2003dynamical}. Even within a single user, the recorded population shifts across days~\cite{gallego2020long,dickey2009single} while fewer electrodes detect spikes as implants age~\cite{hahn2025long,sponheim2021longevity}, causing static decoders to lose accuracy and degrade~\cite{perge2013intra,wilson2026recalibration}.
\restoregeometry
Existing approaches bridge this mismatch through repeated parameter optimization~\cite{wen2023rapid}. Periodically collecting large sets of labeled trials to fine-tune a decoder can restore performance, but doing so interrupts routine BCI use~\cite{jarosiewicz2015virtual,brandman2018rapid,card2026long}. For returning users, cross-day manifold alignment~\cite{degenhart2020stabilization,karpowicz2025stabilizing,jude2022robust} and unlabeled unit-embedding inference~\cite{le2026spint} reduce the need for fresh labels, yet neither can initialize a decoder for a new user with no prior session. A parallel line of work leverages conserved population dynamics~\cite{schneider2023learnable,gosztolai2025marble,jiang2025extracting} for cross-subject decoding~\cite{melbaum2022conserved,safaie2023preserved,wang2023extraction} and pools many sessions and tasks into pretrained foundation models~\cite{azabou2025multi,ye2025generalist}. Even so, when confronted with an unseen neural population, these models still fall back on per-session optimization by fitting new unit embeddings~\cite{ryoo2026generalizable} or fine-tuning network weights on labeled trials~\cite{ye2023neural,azabou2023unified,zhang2025neural,yang2026pretraining}. As a result, adapting to a new brain or degraded recording still demands substantial labeled data and expensive fine-tuning.

Here we replace parameter optimization with in-context inference. We introduce \textbf{PANEA} (\textbf{Pan}-subject \textbf{E}stimation \textbf{A}rchitecture), a motor decoder that calibrates to unseen brains from a few labeled trials with all weights fixed. Rather than storing neuron-specific mappings in trainable weights, PANEA meta-learns a calibration algorithm across diverse real and simulated populations and separates adaptation from decoding into two stages. In the first stage, a shared in-context estimator reads a small set of paired neural and movement information and infers a functional descriptor independently for each recorded unit or channel, without assuming a fixed channel count or ordering. In the second stage, PANEA performs population functional inversion on new trials: incoming neural activity is paired with the inferred descriptors, and combined across units into a shared population state and decoded via temporal attention over the calibration context to predict continuous movement in a single forward pass.

Pretrained solely on macaque motor-execution recordings and simulated trajectories with no human or motor-imagery data, PANEA transferred directly to unseen macaques, novel effectors absent from pretraining (finger and elbow movements and isometric wrist force) and clinical motor-imagery cursor control in six human participants. With ten labeled calibration trials, the frozen model ranked first across all nine offline velocity benchmarks, widened its lead under up to 75\% unit or channel loss after 50 calibration trials and completed calibration in under 2\,s---orders of magnitude faster than fine-tuning competing neural decoders. Remarkably, even pretraining exclusively on synthetic data transferred to real primates and humans, confirming that the model learns a general calibration rule rather than dataset-specific statistics. Consistent with this, the frozen decoder extrapolated to unobserved movement directions and reoriented the output coordinate frame solely from calibration labels. Finally, without explicit supervision, the inferred descriptors recovered cross-species directional tuning under a shared linear probe, while population states aligned macaques and humans within a shared low-dimensional subspace. Together, these results demonstrate that pairing in-context estimation with population functional inversion enables rapid, fine-tuning-free generalization across brains.

\section{Results}\label{sec2}

\subsection{A frozen decoder calibrates from a few labeled trials}

We trained PANEA to implicitly infer the mapping from spikes to movement that could be applied to a new session from a previously unseen individual without any additional fine-tuning (Fig.~\ref{fig1}a). In this meta-learning framework~\cite{kim2019attentive,garnelo2018conditional}, both the number and the tuning of recorded neurons can vary across sessions. Our model learns to infer those mappings from a few labeled trials and uses them to predict movement on other trials from the same session. We used in-context learning (ICL)~\cite{brown2020language,hollmann2025accurate}, which enables transformers to infer functions from few examples~\cite{garg2022can} and dynamics from trajectories~\cite{li2023transformers,cole2026context}. For each new session, the frozen transformer receives the calibration trials as inputs. All weights, including those of the readout, remain fixed.

A few stimulus-response pairs can reveal how a neuron will respond to new stimuli~\cite{cotton2020factorized,yu2026meta,nan2026meta}. We applied this principle to the relationship between motor cortical firing rates and reach kinematics~\cite{georgopoulos1982direction,georgopoulos1986neuronal,moran1999motor,saleh2012encoding}. Many motor cortical neurons show approximately cosine tuning to reach direction~\cite{georgopoulos1982direction,schwartz1988primate,truccolo2008primary}, but firing rates can also vary with speed and trajectory~\cite{moran1999motor,hatsopoulos2007encoding}. In the first stage, PANEA estimates how each unit responds to movement without assuming a particular tuning curve. We trained a shared encoder to extract a \emph{functional signature} for each unit from its spikes and the corresponding movements during calibration. These signatures provide a common basis for comparing units across sessions. In the second stage, PANEA reverses the direction of inference, using the units' signatures and joint activity to estimate the movement encoded by the population. We call this process \emph{population functional inversion}. During reaching, motor cortical populations exhibit low-dimensional dynamics~\cite{churchland2012neural,gallego2017neural,pandarinath2018inferring,gallego2018cortical} that can persist across days~\cite{gallego2020long} and recur across animals~\cite{safaie2023preserved}. To capture these dynamics, PANEA combines each unit's recent spikes with its signature and pools across units to form a population state. The decoder uses the trajectory of this state and the calibration examples to predict movement at each time step.

We evaluated PANEA offline on nine velocity decoding tasks spanning macaque reaching, finger and elbow movements, and human cursor control (Fig.~\ref{fig1}b). We used the first $K$ eligible trials of each session to calibrate PANEA, fit a ridge-regularized Wiener filter~\cite{kao2015single} and fine-tune four neural decoders (POYO-1~\cite{azabou2023unified}, POSSM-GRU~\cite{ryoo2026generalizable}, NDT2~\cite{ye2023neural} and NDT3~\cite{ye2025generalist}). We omitted NDT3 where overlap with its pretraining data could not be excluded. All methods were tested on the same trials, starting at trial~51 (Extended Data Tables~\hyperlink{edtable1}{1} and~\hyperlink{edtable2}{2}).

With 50 labeled trials, PANEA achieved the highest mean velocity $R^2$ on all nine tasks (Fig.~\ref{fig1}c). Reducing the number of labeled trials from 50 to ten widened PANEA's lead over the strongest available baseline on every task. The median difference across tasks rose from 0.039 to 0.136. In a separate test, removing 75\% of neural inputs after calibration with 50 trials yielded a median difference of 0.304 (Fig.~\ref{fig1}d).

With either four or eight calibration trials, sampling evenly spaced reach directions outperformed random sampling in all 38 sessions from five macaques and three people (Fig.~\ref{fig1}e). We evaluated all sampling strategies on the same test reaches within each session. With four trials, median velocity $R^2$ rose from 0.440 for random sampling to 0.522 for four evenly spaced directions. With eight trials, sampling each direction once raised the median from 0.590 to 0.642. Relative to 50 randomly sampled trials in the same session, the median scores were 72.1\% for four evenly spaced directions and 86.1\% for all eight.

To test whether PANEA could learn to calibrate from simulations alone, we varied the source of pretraining data while keeping the number of training updates fixed. Each decoder received 50 labeled trials per test session (Extended Data Fig.~\ref{edfig:6}). Across the nine velocity tasks, mean $R^2$ was 0.647 after synthetic-only pretraining, 0.669 after macaque-only pretraining and 0.678 after joint pretraining. For human cursor control, the corresponding means were 0.687, 0.693 and 0.712.

\subsection{Generalization to new macaques and new datasets}
\begin{figure}[p]
\centering
\includegraphics[width=\linewidth,height=0.70\textheight,keepaspectratio]{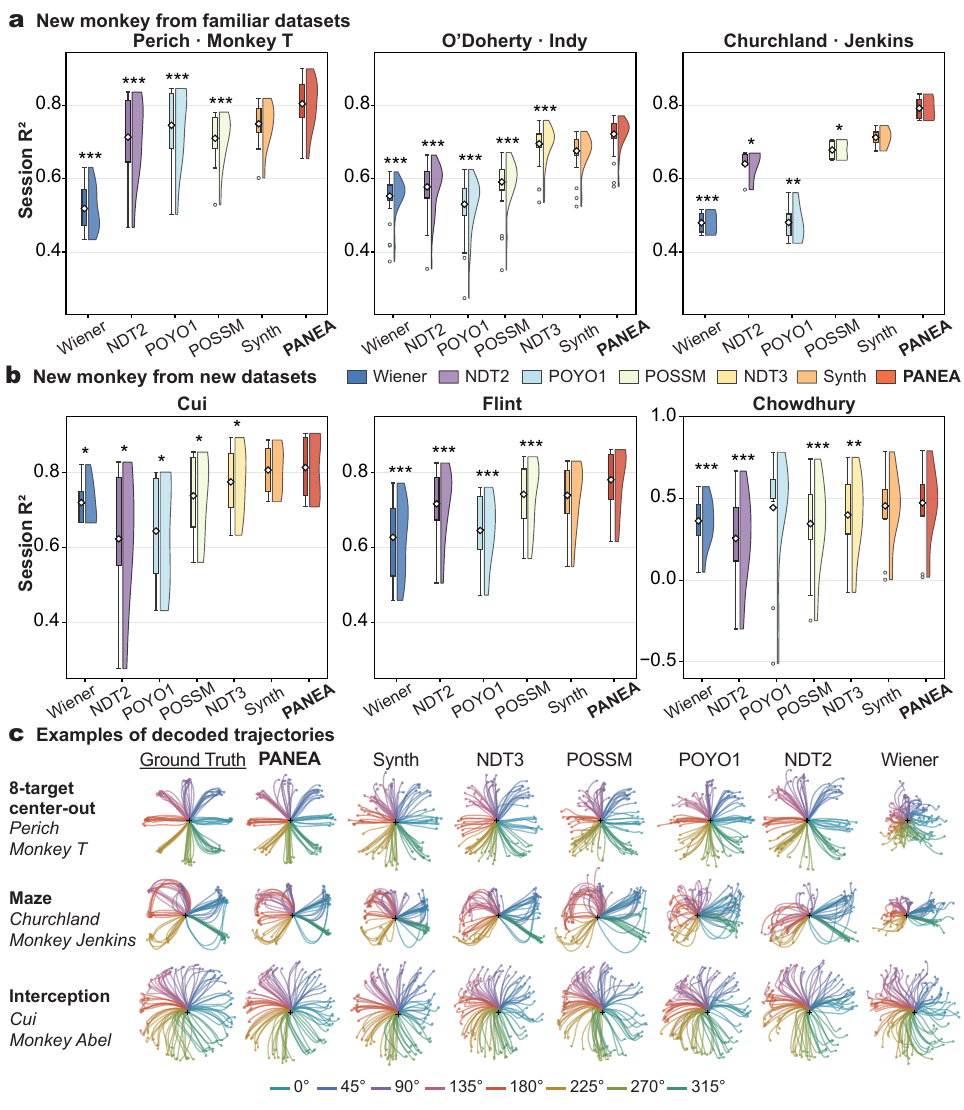}
\caption{\textbf{Reach decoding generalizes to new macaques across six datasets.}
\textbf{a}, Velocity $R^2$ at $K=50$ for three held-out macaques: Perich~T (six center-out and six random-target sessions), O'Doherty~Indy (37 grid-reaching sessions) and Churchland~Jenkins (4 maze sessions). PANEA pretraining included recordings from other macaques in each of these datasets. Synth indicates our model trained using only synthetic data.
\textbf{b}, Corresponding results in Cui (2 sessions from Abel and 4 from Caesar), Flint (12) and Chowdhury (13, handle velocity). All three datasets were excluded from PANEA pretraining. In \textbf{a,b}, half-violins show the distribution of recording scores, diamonds mark means, boxes span the interquartile range and whiskers extend to the furthest values within 1.5 interquartile ranges of the box.
Asterisks indicate higher $R^2$ for our model than for the indicated external baseline (two-sided paired $t$-tests across sessions, Holm correction within each group, $*P<0.05$, $**P<0.01$, $***P<0.001$). The Wiener distribution and test for Chowdhury handle velocity exclude one recording post hoc ($R^2=-7.06$, adjusted $P=0.452$ with all 13, Appendix~\ref{app:statistics}).
NDT3 was omitted from quantitative comparisons for Perich~T, Jenkins and Flint owing to potential overlap with its pretraining data.
\textbf{c}, Reference and decoded trajectories for Perich~T, Jenkins and Abel. The same ten reaches per direction are shown for all methods. Colors indicate reach direction.}
\label{fig2}
\end{figure}

To assess generalization across macaques, we distinguished new animals in familiar datasets from animals in entirely new datasets. For each new session, we used the first $K$ eligible trials to fit the Wiener filter and to fine-tune the pretrained neural baselines (Extended Data Table~\hyperlink{edtable1}{1}). PANEA received the same labeled trials as context, with all weights fixed. We evaluated all decoders on the same subsequent trials. With 50 labeled trials, PANEA scored higher than the strongest external baseline for each dataset (Fig.~\ref{fig2}a).

We first tested PANEA on one new macaque from each of the three datasets used for pretraining~\cite{perich2025long,churchland2012neural,churchland2026neuraldata,o2017nonhuman}. With 50 labeled trials per session, PANEA achieved a mean velocity $R^2$ of 0.804 across six sessions of the center-out reach task and six of the random-target reach task in Perich~T, compared with 0.745 for POYO-1, the strongest available baseline (Fig.~\ref{fig2}a). Across four sessions of the maze task in Churchland~Jenkins, mean $R^2$ was 0.792 for PANEA and 0.678 for POSSM-GRU. In O'Doherty~Indy, the difference was smaller (0.722 for PANEA and 0.695 for NDT3), with higher scores for PANEA in 34 of 37 grid-reaching sessions.

We next examined novel animals from three laboratories absent from pretraining, with the same 50-trial calibration (Fig.~\ref{fig2}b). Abel and Caesar from Cui lab reached toward stationary targets in the manual interception task. Across six sessions, mean hand-velocity $R^2$ was 0.814 for PANEA and 0.775 for NDT3. PANEA scored higher on 315 of 537 matched trials. Across 12 Flint sessions~\cite{flint2012reaching}, the corresponding means were 0.781 for PANEA and 0.742 for POSSM-GRU. In the Chowdhury dataset, the neural signals came from a different cortical region, area~2 of primary somatosensory cortex~\cite{chowdhury2020area2,chowdhury2022area2data}. Mean handle-velocity $R^2$ across the 13 sessions was 0.473 for PANEA and 0.444 for POYO-1. Figure~\ref{fig2}c and Extended Data Fig.~\ref{edfig:2}a show example paths.
With synthetic pretraining alone, mean velocity $R^2$ exceeded that of the strongest external baseline in four of the six datasets. In Abel and Caesar, for example, synthetic-only pretraining yielded a mean $R^2$ of 0.807, close to the 0.814 obtained with joint pretraining.

\subsection{Transfer from macaque motor execution to human cursor control}
\begin{figure}[p]
\centering
\includegraphics[width=\linewidth,height=0.70\textheight,keepaspectratio]{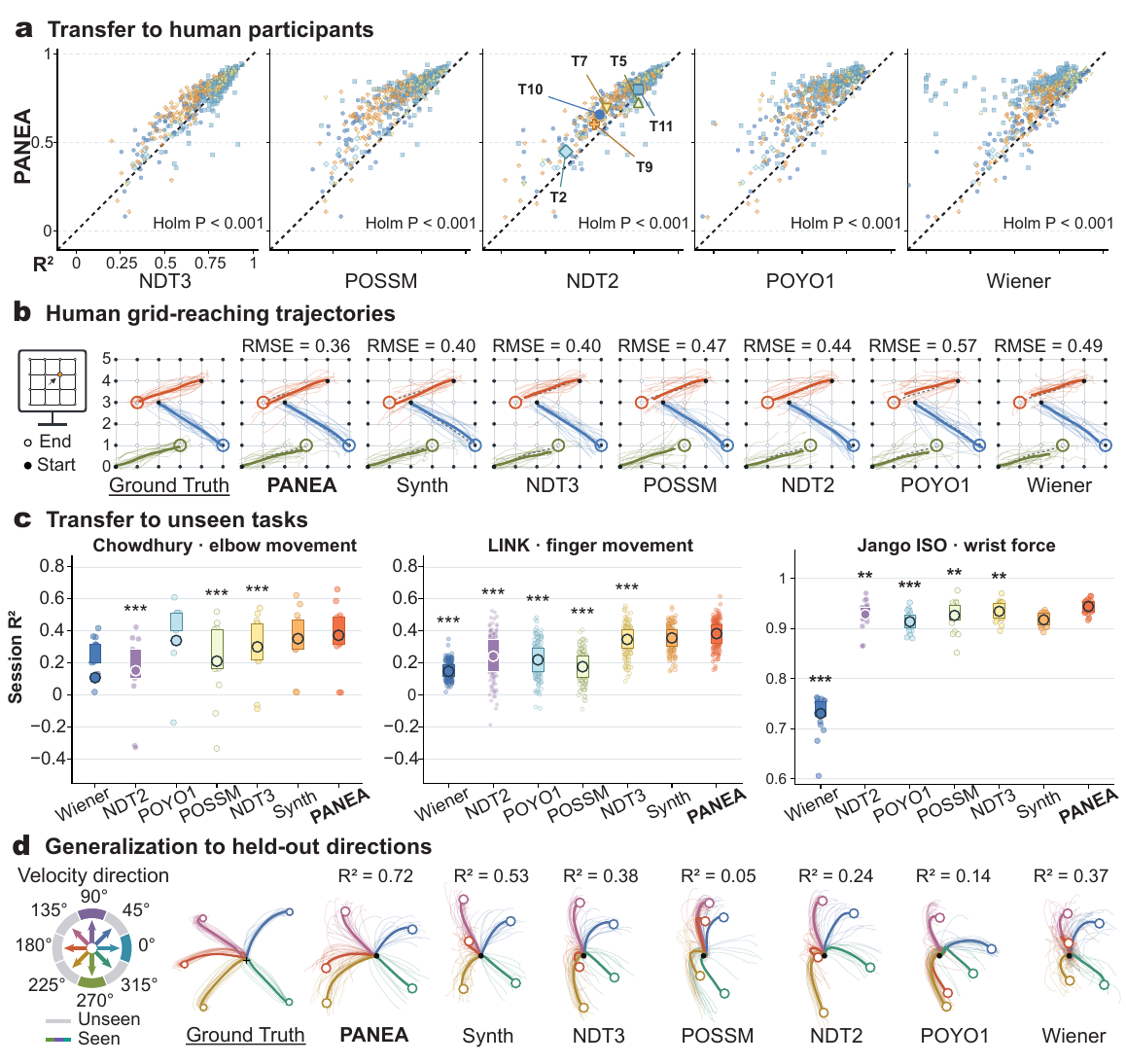}
\caption{\textbf{Training-free generalization to human participants, unseen macaque motor tasks and held-out reach directions.}
\textbf{a}, Cursor-velocity $R^2$ in 533 sessions from six BrainGate participants. Each point compares pretrained PANEA (Ours) with the indicated baseline for the same recording condition. Colors and symbol shapes identify participants across all panels, with participant means shown as large labeled symbols in the central panel (NDT2) for reference. Statistical tests included all sessions, including those with $R^2$ values outside the plotted range.
\textbf{b}, Cursor paths for 54 randomly selected straight reaches from 25 sessions. Thin lines show trials, thick lines show route means and open circles mark targets. Position root-mean-square error (RMSE) is averaged across displayed trials in grid cells.
\textbf{c}, Elbow velocity (Chowdhury, 13 sessions), center-out finger velocity (LINK, 156 conditions), and wrist force (Jango, 20 sessions). Small points, large circles and bars indicate individual scores, means and interquartile ranges, respectively. Wrist force was evaluated using vector $R^2$. Panels \textbf{a--c} use 50 labeled trials for calibration or fine-tuning. Tests in \textbf{a,c} are two-sided paired $t$-tests across recording sessions with Holm correction across five external baselines per task. Asterisks in \textbf{c} indicate higher $R^2$ for PANEA than for the indicated baseline ($*P<0.05$, $**P<0.01$, $***P<0.001$).
\textbf{d}, Generalization to five held-out reach directions in Abel (31 May 2024). Models were calibrated on 43 reaches to three targets ($0^\circ$, $90^\circ$ and $270^\circ$) and tested on all remaining 89 reaches to the remaining five targets. Colors indicate test directions. Scores show vector $R^2$ for velocity pooled across test reaches.
In \textbf{b,d}, thin and thick lines indicate individual trajectories and their means, respectively.}
\label{fig3}
\end{figure}

To test transfer across species, we next applied PANEA to threshold crossings recorded from BrainGate participants during cursor control~\cite{hahn2025long,hahn2026dataset}. No human sessions were used to pretrain the decoder for this comparison. A Wiener-filter screen based on the first 50 trials retained 533 of all eligible recordings, drawn from six participants.

With 50 labeled trials, mean cursor-velocity $R^2$ was 0.722 for PANEA and 0.683 for NDT3 (Fig.~\ref{fig3}a). PANEA scored higher than NDT3 in 411 of the 533 conditions. Five of six participants had a higher mean score with PANEA (Extended Data Fig.~\ref{edfig:1}a). We integrated the decoded velocities to visualize cursor paths on grid-reaching trials (Fig.~\ref{fig3}b and Extended Data Fig.~\ref{edfig:1}b).

Without performance-based screening, PANEA's advantage over NDT3 was largest when labeled trials were scarce (Extended Data Fig.~\ref{edfig:1}f). With five labels, mean $R^2$ across conditions was 0.336 for PANEA and 0.194 for NDT3. With ten labels, PANEA scored higher in 1,071 of 1,206 sessions (mean $R^2$, 0.447 versus 0.347). Across all unscreened human sessions at 50 calibration trials, mean $R^2$ was 0.602 for PANEA, 0.586 for the synthetic-only decoder and 0.592 for NDT3. Neither comparison with NDT3 was significant (Holm-adjusted $P=0.377$ and $0.479$, respectively, Extended Data Fig.~\ref{edfig:1}g).

\subsection{Transfer to new movements and tasks}

We then tested three datasets containing novel movements and tasks absent from pretraining (Fig.~\ref{fig3}c).
For the Chowdhury dataset, we replaced handle velocity with elbow velocity in the calibration trials from the same 13 area~2 sessions~\cite{chowdhury2020area2}. Mean elbow-velocity $R^2$ was 0.372 for PANEA and 0.340 for POYO-1. For the center-out finger task in LINK~\cite{temmar2025link}, mean $R^2$ across 156 sessions from one macaque was 0.383 for PANEA and 0.347 for NDT3. Including the 156 random-target conditions gave means of 0.380 and 0.349 (Fig.~\ref{fig1}c). We further evaluated transfer to a reach-grasp-manipulate
task in two macaques~\cite{d2022cortico}
and a forelimb joystick task in six mice~\cite{park2022motor}.
Mean $R^2$ was 0.820 for forearm velocity and 0.172 for
joystick velocity, compared with 0.817 for POSSM-GRU and
0.172 for NDT3, respectively
(Extended Data Fig.~\ref{edfig:2}b). 

We then tested a task in which the animal controlled a cursor by exerting isometric wrist force~\cite{ma2023using}. In this new task, mean vector $R^2$ for wrist force across all sessions from monkey Jango was 0.944 for PANEA and 0.934 for NDT3 (Fig.~\ref{fig3}c and Extended Data Fig.~\ref{edfig:2}b,c). A single calibration set also supported force tracking across eight profiles, including ramps and oscillations of increasing frequency, in MC PacMan~\cite{marshall2022flexible,amematsro2025pacman} (pooled $R^2=0.813$ over 128 test trials, Extended Data Fig.~\ref{edfig:2}d).

Finally, we evaluated whether PANEA could reconstruct reaches in directions absent from calibration. In one session from Abel, we supplied 43 reaches to the rightward, upward and downward targets. Across 89 reaches to the five omitted targets, vector $R^2$ for velocity was 0.72 for PANEA, and 0.38 for NDT3 (Fig.~\ref{fig3}d). We rotated and tested four direction mask patterns among eight orientations. Mean accuracy across rotations was lowest when the three targets clustered together (Extended Data Fig.~\ref{edfig:3}). Rotating the targets also changed which reaches were tested. The fixed-test comparison in Fig.~\ref{fig1}e isolated the effect of calibration coverage.

\subsection{Decoding with fewer labels and missing neural inputs}
\begin{figure}[p]
\centering
\includegraphics[width=\linewidth,height=0.70\textheight,keepaspectratio]{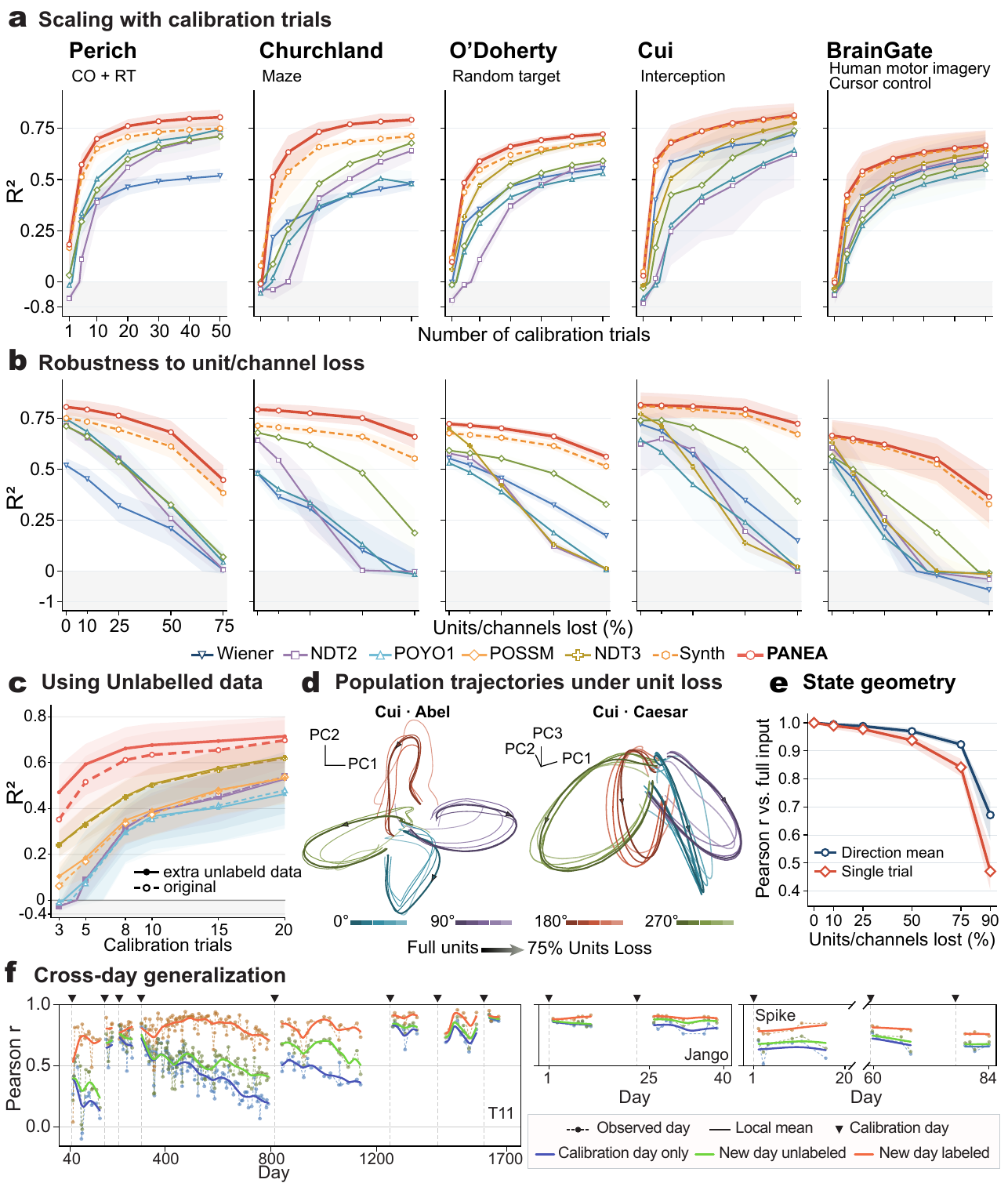}
\caption{\textbf{Motor decoding with fewer calibration trials, missing neural inputs and cross-day calibration.}
\textbf{a}, Mean velocity $R^2$ with 1--50 labeled calibration trials and all neural channels/units.
\textbf{b}, Performance on the same tasks with 0--75\% of units or channels removed at test time after calibration with all channels/units at $K=50$.
In \textbf{a,b}, BrainGate scores were averaged across sessions within each participant and then across participants.
\textbf{c}, Mean velocity $R^2$ for five decoders across six individuals (25 sessions, 1,595 test trials) using $K$ labeled trials alone (dashed) or with $50-K$ additional unlabeled trials (solid). Each decoder used its own velocity predictions as labels for the additional trials.
\textbf{d}, Population trajectories in Abel and Caesar projected onto fixed principal component (PC) axes. We obtained these axes using PCA on population states from Perich~C and M. The hue indicates reach direction and shade indicates the fraction of units removed.
\textbf{e}, Correlation of pairwise distances between population states before and after input loss, computed separately for direction means and individual trials. Lines and shading indicate the mean and range across four sessions (Abel, Caesar, T5 and T11).
\textbf{f}, Cross-day decoding performance in T11, Jango and Spike, measured by Pearson correlation between decoded and reference cursor velocities. Calibration used 50 labeled trials from an earlier day (blue), those trials plus 50 unlabeled trials from the new day paired with predicted velocities (green), or 50 labeled trials from the new day alone (orange). Points mark individual days, curves show local means and triangles indicate calibration days.}
\label{fig4}
\end{figure}

We varied $K$ from 1 to 50 across seven calibration budgets and evaluated PANEA and external baselines on the same subsequent trials, starting at trial~51 (Fig.~\ref{fig4}a and Extended Data Fig.~\ref{edfig:4}). Across four macaque cohorts and BrainGate, the first 20 labeled trials yielded 90--95\% of the mean velocity $R^2$ obtained with 50 (Fig.~\ref{fig4}a).

To test the decoding robustness to input neural loss~\cite{sussillo2016making,degenhart2020stabilization}, we removed units or channels after 50-trial calibration (Fig.~\ref{fig4}b). With 75\% of inputs lost, PANEA retained the highest mean $R^2$ on all nine tasks (Fig.~\ref{fig1}d). In Abel and Caesar, mean $R^2$ was 0.722 for PANEA and 0.343 for POSSM-GRU, the strongest baseline. In BrainGate, the corresponding participant-weighted means for PANEA and POSSM-GRU were 0.364 and $-0.051$ (Extended Data Fig.~\ref{edfig:1}a). As neural input loss increased, our model's internal modeling of population state remained robustly distinguishable (Fig.~\ref{fig4}d). We quantified this observation in four example sessions including two from people, by comparing the distances between population states with and without input loss. Direction-averaged trajectories preserved these distances more closely than individual trials did (Fig.~\ref{fig4}e). 

Unlabeled neural data improved decoding when only a few labeled trials were available. In 25 sessions from six individuals, we used the first $K$ labeled trials to predict velocities on the remaining $50-K$ unlabeled calibration trials. We added the spikes from these trials and their predicted velocities to the context, keeping the model weights fixed. We compared the two contexts on the same subsequent trials (Fig.~\ref{fig4}c). With three labeled trials, adding 47 unlabeled trials increased mean $R^2$ from 0.352 to 0.471. With 20 labeled trials, adding the remaining 30 yielded a smaller gain, from 0.698 to 0.715. A similar benefit of unlabeled data was reported during few-shot fine-tuning~\cite{mao2026leveraging}. We further tested whether unlabeled trials could improve decoding on a new day. We used 50 labeled trials from an earlier day to predict velocities on the first 50 unlabeled trials of each later day (Fig.~\ref{fig4}f). Adding these spikes and predicted velocities to the context increased the mean correlation between decoded and measured cursor velocity from 0.828 to 0.861 in Jango, 0.660 to 0.693 in Spike and 0.485 to 0.576 in T11. In all three individuals, 50 measured labels from the new day yielded higher correlations.

\subsection{Calibration speed and decoding accuracy over time}

We first measured the computational cost of calibration and inference on a 192-channel recording from T11. With the model and data loaded, PANEA encoded 50 labeled trials in 1.28\,s on its first pass. Fitting the Wiener filter took 3.22\,s, and fine-tuning the four neural baselines took 304--1,594\,s. Across a separate set of 24 sessions from six macaques and six human participants, the median time to encode 50 calibration trials after warm-up was 315\,ms (Appendix~\ref{app:replay}). On the T11 recording, PANEA decoded each 20-ms bin in a median of 7.99\,ms, reduced to 3.01\,ms with CUDA graphs (Extended Data Fig.~\ref{edfig:7}a). These measurements exclude signal acquisition and cursor control.

We next asked how long a single calibration remained effective. We replayed nine continuous recording segments from Indy, one per day, without recalibrating within a segment. Each segment lasted 10--49\,min (173\,min in total). Mean velocity $R^2$ for PANEA declined from 0.727 in the first fifth of each segment to 0.661 in the last, compared with 0.692 and 0.634 for NDT3, respectively (Extended Data Fig.~\ref{edfig:7}b). Extended Data Fig.~\ref{edfig:7}c,d shows the longest segment and a selected example from a separate 1-minute query.

\subsection{Shared representations of movement direction across individuals}
\begin{figure}[p]
\centering
\includegraphics[width=\linewidth,height=0.62\textheight,keepaspectratio]{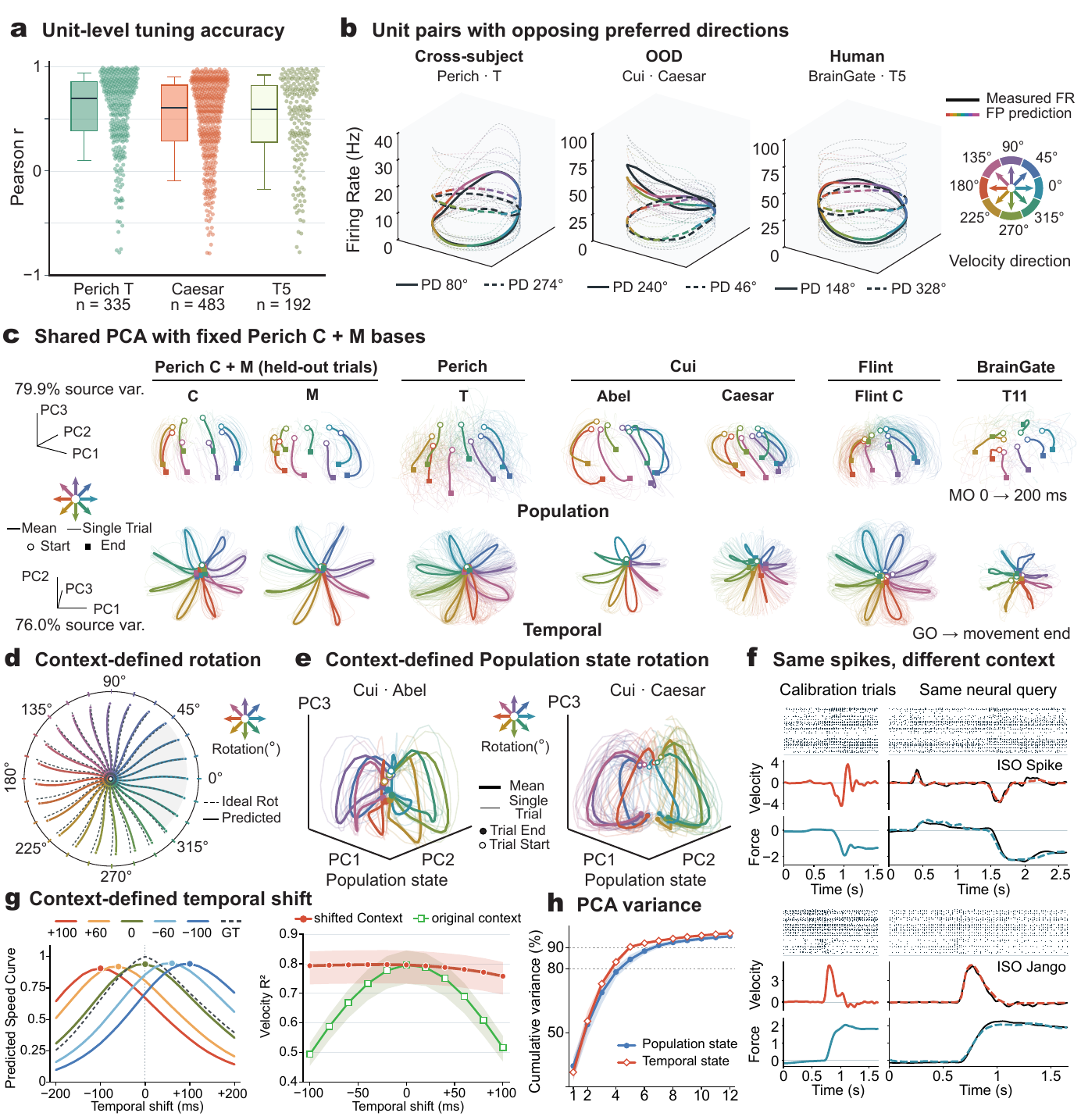}
\caption{\textbf{Directional tuning and calibration label-dependent decoding of the same neural activity.}
\textbf{a}, Pearson's $r$ across eight directions between measured average firing rates within that bin (including calibration trials) and rates predicted from functional signatures by a ridge probe fitted in Perich~C and M. Points denote units or channels. Boxes show medians and quartiles. Whiskers extend to the outermost observations within the 10th--90th percentiles.
\textbf{b}, Measured (black) and predicted (colour) tuning curves for two groups of five units with opposing preferred directions (PDs). Solid and dashed lines distinguish the two groups. Thin lines show units and thick lines group means.
\textbf{c}, Population (top) and temporal (bottom) states projected onto fixed principal component (PC) axes separately fitted in C and M. Thin lines show individual trials and thick lines shows direction means. MO means movement onset; GO means go cue.
In \textbf{d--g}, we varied the labels of 50 calibration trials while keeping both calibration and test spikes fixed.
\textbf{d}, Mean paths decoded from 45 rightward reaches as calibration velocities were rotated in $15^\circ$ increments (solid). Dashed lines show the corresponding rotations of the mean path decoded at $0^\circ$.
\textbf{e}, Population state trajectories in Abel and Caesar projected onto fixed PC axes under eight label rotations. Colors in \textbf{d,e} indicate the imposed rotation. We obtained these PC axes using PCA on population states from Perich~C and M.
\textbf{f}, Cursor velocity and wrist force decoded from identical test spikes using different calibration labels. One calibration trial (left) and one test trial (right) are shown for each macaque (ISO Spike and ISO Jango). Black lines show measured signals and colored dashed lines show predictions. Horizontal components are expressed in calibration standard deviations.
\textbf{g}, Mean normalized speed aligned to the measured speed peak (left, 704 trials). At each temporal shift $s$, velocity $R^2$ was evaluated against the same shifted target $v(t+s)$ using original or shifted calibration labels (right, 864 trials from 24 recordings). Shading indicates 95\% bootstrap confidence intervals.
\textbf{h}, Cumulative variance explained by successive PCs of the population and temporal states in six recordings from Abel and Caesar. Bands span the 5th--95th percentiles across recordings and random samples of 50 trials.}
\label{fig5}
\end{figure}

Inspired by work recovering neuronal tuning from models of mouse visual cortex~\cite{wang2025foundation}, we tested whether PANEA's functional signatures captured how firing rates varied with movement direction. Using 72 sessions from Perich~C and M, we fitted a ridge regression to predict each unit's firing rate in eight directions from its functional signature. Applied unchanged to other individuals, the probe distinguished groups of units with opposing directional preferences in Perich~T, Caesar and human participant T5 (Fig.~\ref{fig5}a,b), as well as in Chowdhury~H and Reggie (Extended Data Fig.~\ref{edfig:5}a). With 50 calibration trials, the median within-unit correlation across directions between predicted firing rates and those measured on held-out trials was 0.593 in Perich~T and 0.529 in Caesar. Increasing the number of labeled trials generally reduced firing-rate error, although directional tuning remained weakly predictable in some individuals (Extended Data Fig.~\ref{edfig:5}b).

Low-dimensional projections of motor cortical activity have revealed similar dynamics during movement in macaques and humans~\cite{churchland2012neural,pandarinath2015neural,rizzoglio2023monkeys}. Similarly, we observed PANEA's internal representations of neural population represented movement direction in a common coordinate system across subjects and species. In six sessions from Abel and Caesar, the first seven principal components (PCs) of the population state and the first five of the temporal state accounted for at least 90\% of the variance on average (Fig.~\ref{fig5}h). To compare individuals, we fitted separate PC axes for the two states using only Perich~C and M. Projected onto these fixed axes, trajectories in other macaques and T11 separated by movement direction at both stages (Fig.~\ref{fig5}c).

\subsection{Calibration labels specify the readout from identical spikes}

Changing the calibration labels could switch the decoded signal. In the isometric wrist task~\cite{ma2023using,ma2023isodata}, we paired the same calibration spikes with either cursor velocity or wrist force (Fig.~\ref{fig5}f). In the example from Jango, predicted cursor velocity fell back to nearly zero while predicted wrist force remained elevated.

We varied the labels paired with 50 calibration trials while keeping both calibration and test spikes fixed. As we rotated the velocity labels in $15^\circ$ steps, the paths decoded swept out a full circle (Fig.~\ref{fig5}d). Across 864 reaches from 24 sessions, the mean absolute difference between the imposed and decoded rotations was $2.9^\circ$ overall and $3.3^\circ$ for rotations beyond $\pm45^\circ$. In Abel and Caesar, the effect was evident in the population state trajectories evoked by the same test spikes with rotation (Fig.~\ref{fig5}e).

We paired calibration spikes at time $t$ with velocity at $t+s$, varying $s$ from $-100$ to $+100$\,ms within the range used during training. Pairing spikes with later velocities advanced the decoded speed peak, whereas pairing them with earlier velocities delayed it (Fig.~\ref{fig5}g). At each offset we scored both the original and shifted calibrations against the same target, $v(t+s)$. Matching the calibration to the target increased velocity $R^2$ from 0.517 to 0.758 at $+100$\,ms and from 0.494 to 0.793 at $-100$\,ms. Thus, the examples specified the behavioral variable, spatial coordinates and timing of the signal recovered from identical neural activity.

\section{Discussion}\label{sec3}

This study shows that a neural decoder pretrained on real and synthetic populations can learn a calibration algorithm that transfers across individuals, tasks and species. After training on macaque sessions and simulations alone, PANEA decoded cursor velocity offline in six human participants. For each recording, it used the same paired examples of neural activity and movement that we used to fine-tune the available neural baselines~\cite{azabou2023unified,ryoo2026generalizable,ye2023neural,ye2025generalist}. All weights in PANEA, including those of the readout, remained fixed. With ten labeled trials, the decoder achieved the highest mean velocity $R^2$ on all nine offline tasks. On each task, its margin over the strongest available baseline was larger with ten trials than with 50 (Fig.~\ref{fig1}c,d). To our knowledge, we are the first to demonstrate a method that can simultaneously generalize across subjects, tasks, and species without any fine-tuning.

A single reach provides a common reference for interpreting the activity of every recorded unit. Two units that respond similarly during a rightward reach may respond differently during an upward reach. Sampling across directions could help the decoder distinguish these units. This may explain why calibration with four evenly spaced targets yielded more accurate predictions on the same test reaches than calibration with four adjacent targets (Fig.~\ref{fig1}e). Estimating each unit's functional signature from examples allows the decoder to work with a new set of neurons in every recording. We exploited this property in simulations by varying preferred directions, firing rates and response delays across populations. After pretraining solely on simulations, PANEA could calibrate to real macaque and human recordings (Extended Data Fig.~\ref{edfig:6}b). These findings extend in-context learning from tabular prediction~\cite{hollmann2025accurate} and our previous work on visual encoding and decoding~\cite{yu2026meta,nan2026meta} to continuous motor decoding.

A linear probe fitted to signatures from two macaques predicted directional tuning in other macaques and in a human participant. Prediction accuracy varied across individuals (Fig.~\ref{fig5}a,b and Extended Data Fig.~\ref{edfig:5}b). When projected onto axes fitted in the same two macaques, population trajectories from new individuals separated by movement direction (Fig.~\ref{fig5}c). Motor cortical dynamics can persist across days~\cite{gallego2020long} and recur across animals performing similar movements~\cite{safaie2023preserved}. The directional structure in PANEA could reflect these conserved dynamics, the common objective of predicting movement, or both.

Calibration examples also specified what to decode from the same spikes. In the isometric wrist task, the cursor could stop while wrist force remained elevated. Changing only the calibration labels switched the prediction between cursor velocity and wrist force (Fig.~\ref{fig5}f). Rotating the labels redirected the decoded reaches, and shifting the labels in time advanced or delayed the predicted speed peak (Fig.~\ref{fig5}d,g). Rotations also altered population states upstream of the readout (Fig.~\ref{fig5}e). PANEA uses labels to estimate unit signatures and to build a memory of calibration trials. Rotating the labels in one pathway at a time could distinguish their contributions.

The distinction between losing and replacing a neural input matters for long-term BCI use~\cite{tan2025crrl}. When a channel drops out, the remaining inputs retain their own signatures. If an electrode begins recording a different neuron, the decoder may interpret its spikes using an outdated signature. Adding trials labeled by PANEA on a new day increased the correlation between decoded and measured velocities in Jango, Spike and T11 (Fig.~\ref{fig4}f). In T11, however, $R^2$ declined slightly. Aligning population activity across days~\cite{degenhart2020stabilization,karpowicz2025stabilizing} or inferring unit embeddings from unlabeled spikes~\cite{le2026spint,arora2025know} could help address changes in the recorded population.

For a new BCI user, the practical question is how soon reliable control begins. Our next goal is to test PANEA in closed-loop cursor control during everyday activities such as controlling robotics and writing a message. In our offline velocity benchmarks, testing began at trial~51 even when the decoder received only a few examples. In a closed-loop study, users could begin typing on an on-screen keyboard as soon as calibration ends. We could then measure the time from the first calibration trial to a correctly typed message, including time spent correcting errors, and track how often users need to recalibrate during daily use at home.

In our earlier work on visual encoding, we used image-response pairs to predict how individual voxels in visual cortex would respond to new images~\cite{yu2026meta}. We then inverted these encoding models to decode the semantic content of images from fMRI in new participants~\cite{nan2026meta}. PANEA extends this principle to continuous motor decoding, using the inferred movement preferences of individual units to interpret ongoing spiking activity. We plan to test whether this approach can shorten calibration for other BCIs, including those that decode attempted speech or predict patterns of muscle activation measured by electromyography. More broadly, we envision a framework in which brain-computer interfaces learn what to decode and how to decode it from a small number of examples provided by each individual.

\section{Methods}\label{sec4}

\subsection{Study design and recordings}\label{sec:datasets-splits}

We evaluated motor decoding offline using previously collected intracortical recordings (Table~\ref{tab:datasets}). The nine velocity benchmarks spanned macaque reaching, elbow and finger movements, and human cursor control (Fig.~\ref{fig1}b--d). We pooled the two LINK finger tasks for this comparison. Additional experiments examined other readouts, including wrist force.

In BrainGate~\cite{hahn2025long,hahn2026dataset}, each participant could contribute several recording conditions per day (Appendix~\ref{app:cohorts}). We fitted a reference Wiener filter on trials 1--40 of each condition and measured cursor-velocity $R^2$ on trials 41--50. Of 1,233 eligible conditions, 533 from six participants exceeded an average $R^2$ of 0.4 across the two axes. We also evaluated cursor decoding without a performance threshold (Extended Data Fig.~\ref{edfig:1}f,g).

\subsection{Pretraining and in-context decoding}

We pretrained PANEA on 115 recordings from five macaques and 400 simulated recordings. In each episode, PANEA used labeled trials to predict behavior during later intervals of the same recording. We varied the readout across episodes without supplying tuning curves or matching neurons across recordings. We also pretrained PANEA on simulations alone. A separate experiment compared macaque, synthetic and joint pretraining under equal training budgets (Extended Data Fig.~\ref{edfig:6} and Appendix~\ref{app:pretraining}).

For a new recording, PANEA received $K$ calibration trials $\mathcal S=\{(X_k,Y_k)\}_{k=1}^{K}$, where $X_k$ denotes counts of spikes or threshold crossings in 20-ms bins and $Y_k$ the corresponding behavioral labels. On a test trial, the prediction at time $t$ was
\begin{equation}
  \widehat y_t=f_\theta(X^q_{\leq t},\mathcal S),
  \label{eq:task}
\end{equation}
where $X^q_{\leq t}$ denotes test activity up to and including bin $t$. A shared encoder estimated a functional signature for each unit or channel from the calibration trials. PANEA combined these signatures with ongoing activity to form a population state and decoded movement from the sequence of states and the calibration examples. All weights, including the readout, remained fixed during calibration and testing (Fig.~\ref{fig1}a and Appendix~\ref{app:decoder}).

\subsection{Calibration and baseline comparisons}\label{sec:baseline-benchmarking}

For the nine velocity benchmarks, each decoder received the first $K$ eligible trials in chronological order, with $K\in\{1,5,10,20,30,40,50\}$. Testing began at trial~51 for every $K$, keeping the test movements fixed. We used the same examples to fit a ridge-regularized Wiener filter~\cite{kao2015single} and to fine-tune POYO-1, POSSM-GRU, NDT2 and NDT3~\cite{azabou2023unified,ryoo2026generalizable,ye2023neural,ye2025generalist}. We omitted NDT3 where we could not rule out overlap with its pretraining data. We scored non-causal POYO-1 predictions at native behavioral timestamps and the other predictions on a 20-ms grid (Extended Data Table~\hyperlink{edtable1}{1} and Appendix~\ref{app:baselines}).

\subsection{Tests of calibration and neural representations}

We varied the directions of calibration reaches while holding test reaches fixed. We also tested generalization to targets omitted from calibration (Appendix~\ref{app:trajectories}). Other experiments examined the effects of removing neural inputs after calibration and adding trials labeled by the decoder within or across days (Fig.~\ref{fig4} and Appendix~\ref{app:updates}). We timed calibration and decoding separately and assessed performance during continuous offline replay (Appendix~\ref{app:replay}).

We used a linear probe to assess directional tuning and principal component analysis to compare population trajectories. We fitted the probe and projection axes in two macaques and applied them unchanged to other individuals (Appendix~\ref{app:representations}). To isolate the effect of calibration labels, we held all spikes fixed and switched the readout between cursor velocity and wrist force, rotated velocity vectors or shifted the labels in time (Fig.~\ref{fig5} and Appendix~\ref{app:labels}).

\subsection{Scoring and statistical analysis}

Within each recording condition, we pooled valid test samples, including zero velocities, and excluded missing labels and padding. For the nine velocity benchmarks, we computed $R^2$ for each coordinate, averaged the two scores and then averaged across recording sessions within each task. In Fig.~\ref{fig1}c,d, we subtracted the highest mean score among eligible external baselines from PANEA's mean for each task and reported the median of the nine differences. We paired scores by recording condition for two-sided $t$-tests and applied Holm correction across external baselines within each comparison group (Appendix~\ref{app:statistics}).

\section*{Data availability}
\textbf{Human source recordings are available from Dryad~\cite{hahn2026dataset}. Table~\ref{tab:datasets} lists the sources of the macaque recordings.}

\section*{Code availability}
\textbf{Code for our method will be released upon publication.}

\section*{Acknowledgments}
\textbf{We are grateful to the participants in the BrainGate and BrainGate2 clinical trials for their time and commitment, and to the BrainGate Consortium for making the human intracortical recordings publicly available. We would like to thank Joel Ye and the co-authors of NDT3, Mehdi Azabou and the authors of POYO, and the authors of \texttt{torch\_brain} for their excellent codebase. We thank Robert D. Flint and colleagues for contributing the reaching recordings made available through DREAM at CRCNS.org. We also thank all investigators who collected, curated and openly shared the macaque and mouse datasets used in this study. Their contributions made it possible to evaluate motor decoding across laboratories, behavioral tasks and species.}
\section*{Funding}
\textbf{This work was supported by grants from the Brain Science and Brain-like Intelligence Technology—National Science and Technology Major Project (2026ZD0220300), Hong Kong Early Career Scheme (27210826), and Major Program of National Natural Science Foundation of China (T2594604033).}
% \section*{Author contributions}
% \textbf{[MATERIAL NEEDED: author names and verified contributions.]}
% \section*{Competing interests}
% \textbf{[MATERIAL NEEDED: declarations from all authors; do not assume none.]}
\clearpage
\bibliography{sn-bibliography}
\newgeometry{hmargin=10mm,vmargin=14mm,bindingoffset=0mm}
\begin{landscape}
\pagestyle{empty}
\makeatletter
\setlength{\@fptop}{0pt}
\renewcommand{\@tablecaption}[2]{%
  {\raggedright\sffamily\bfseries
   {\fontsize{13}{15}\selectfont #1\par}
   \vspace{3pt}{\fontsize{11}{13}\selectfont #2\par}}}
\makeatother

\begin{table}[p]
\centering\sffamily
\setlength{\belowcaptionskip}{4pt}
\caption{Datasets used for pretraining and evaluation.}
\label{tab:datasets}
\fontsize{9.5}{10.4}\selectfont
\setlength{\tabcolsep}{2pt}
\setlength{\defaultaddspace}{2.6pt}
\renewcommand{\arraystretch}{0.97}
\newcommand{\TCell}[1]{\begin{tabular}[t]{@{}l@{}}#1\end{tabular}}
\newcommand{\THead}[2][l]{{\bfseries\begin{tabular}{@{}#1@{}}#2\end{tabular}}}
\newcommand{\TBand}[1]{%
  \rowcolor{TableOneSection}[0pt][0pt]
  \multicolumn{9}{@{}l@{}}{\rule[-3.6pt]{0pt}{12.5pt}\textbf{#1}}\\
  \addlinespace[3pt]}

\begin{tabular*}{\linewidth}{@{\extracolsep{\fill}}lllllllr@{\hspace{12pt}}r@{}}
\toprule
\textbf{Dataset} & \textbf{Subjects} & \textbf{Task} & \textbf{Decoded variable}
  & \THead{Brain\\region(s)} & \THead{Electrode array\\(channels)}
  & \THead{Neural input\\type} & \THead[r]{Recordings\\$n$}
  & \THead[r]{Input count\\per recording} \\
\midrule
\TBand{Pretraining}
Perich et al.~\cite{perich2025long} & C, M and J
  & \TCell{Center-out reach and\\random-target reach} & 2D cursor velocity
  & M1, PMd & Utah (96) & \TCell{Sorted units (C, M)\\and TCs (J)} & 99 & 65 (18--353) \\
\addlinespace
O'Doherty et al.~\cite{o2017nonhuman} & Loco
  & Grid & 2D cursor velocity & M1, S1 & Utah (96)
  & \TCell{Sorted units and\\residual TCs} & 10 & 563 (514--626) \\
\addlinespace
Churchland et al.~\cite{churchland2012neural,churchland2026neuraldata} & Nitschke
  & Maze & 2D cursor velocity & M1, PMd & Utah (96) & TCs & 6 & 191 (191--192) \\
\addlinespace[5pt]
\TBand{Macaque evaluation}
Perich et al.~\cite{perich2025long} & T
  & Center-out reach & 2D cursor velocity & M1, PMd & Utah (96) & Sorted units & 6 & 57 (45--65) \\
\addlinespace
Perich et al. & T
  & Random-target reach & 2D cursor velocity & M1, PMd & Utah (96) & Sorted units & 6 & 59 (36--73) \\
\addlinespace
O'Doherty et al.~\cite{o2017nonhuman} & Indy
  & Grid & 2D cursor velocity & M1, S1 & Utah (96)
  & \TCell{Sorted units and\\residual TCs} & 37 & 272 (231--465) \\
\addlinespace
Churchland et al.~\cite{churchland2012neural,churchland2026neuraldata} & Jenkins
  & Maze & 2D cursor velocity & M1, PMd & Utah (96) & TCs & 4 & 191 \\
\addlinespace
\TCell{Pei et al.~\cite{pei2021neural,churchland2022mcmaze}\\(NLB MC\_Maze)} & Jenkins
  & Maze & 2D hand velocity & M1, PMd & Utah (96) & Sorted units & 1 & 182 \\
\addlinespace
Cui & Abel and Caesar
  & Center-out reach & 2D hand velocity & M1, PMd & Utah (64, 128) & Sorted units & 6 & 137 (77--197) \\
\addlinespace
Flint et al.~\cite{flint2012reaching} & C
  & Center-out reach & 2D hand velocity & M1 & Silicon array (96) & Sorted units & 12 & 191 (189--246) \\
\addlinespace
Chowdhury et al.~\cite{chowdhury2020area2,chowdhury2022area2data} & C, H and L
  & Reaching & \TCell{2D handle and\\elbow velocities} & S1 area 2 & Utah (96)
  & Sorted units & 13 & 38 (12--83) \\
\addlinespace
\TCell{Temmar et al.~\cite{temmar2025link,temmar2025linkdata}\\(LINK)} & N
  & \TCell{Center-out\\finger movement (CO)} & 2D finger-group velocity
  & M1 hand area & Utah (64) & TCs & 156 & 96 \\
\addlinespace
Temmar et al. & N
  & \TCell{Random-target\\finger movement (RD)} & 2D finger-group velocity
  & M1 hand area & Utah (64) & TCs & 156 & 96 \\
\addlinespace
Ma et al.~\cite{ma2023using,ma2023isodata} & Spike and Jango
  & \TCell{Isometric wrist\\force control} & \TCell{2D cursor kinematics,\\wrist force}
  & M1 & Utah (96) & TCs & 38 & 89.5 (73--96) \\
\addlinespace
Even-Chen et al.~\cite{even2019structure,evenchen2022delaydata} & \TCell{JenkinsC\\and Reggie}
  & \TCell{Instructed-delay\\center-out reach} & 2D hand velocity
  & M1, PMd & Utah (96) & TCs & 12 & 192 \\
\addlinespace
\TCell{D'Aleo et al.~\cite{d2022cortico}\\(Rochester)} & X and Y
  & \TCell{Reach, grasp\\and manipulate} & \TCell{2D forearm\\velocity (XZ)}
  & \TCell{M1, PMv, PMd (X)\\M1, PMv (Y)} & FMA (16) & Sorted units & 4 & 127 (101--159) \\
\addlinespace[5pt]
\TBand{Human evaluation}
\TCell{Hahn et al.~\cite{hahn2026dataset}\\(BrainGate)} & 6 participants
  & BCI cursor control & 2D cursor velocity & \TCell{Precentral\\hand knob}
  & Utah (96) & TCs & 533 & 192 (96--192) \\
\bottomrule
\end{tabular*}

\par\smallskip
\begin{minipage}{\linewidth}
\sffamily\fontsize{8.8}{10.2}\selectfont\raggedright
\setlength{\parskip}{2.5pt}
Five macaques contributed 115 pretraining recordings, including 68 from Perich~C, 28 from M and 3 from J.
According to the recording metadata, 40 of 99 Perich pretraining recordings included PMd and 7 of 37 Indy recordings included S1.
He Cui's laboratory at the Chinese Institute for Brain Research, Beijing (CIBR), provided the Abel and Caesar recordings.\par
Both Chowdhury readouts used the same 13 recordings. One of 38 Ma recordings lacked wrist force data.
The BrainGate count includes only recording conditions that passed screening (Section~\ref{sec:datasets-splits}).\par
Parentheses in the electrode column indicate channels per array. For Cui, the M1 and PMd arrays each had 64 channels in Abel and 128 in Caesar. Flint used a Blackrock silicon microelectrode array. LINK used 96 channels from two 64-channel arrays.
Input counts are shown as the median (range) of retained units or channels before padding, or a single value if constant.
O'Doherty counts include sorted units plus one input per channel with unassigned threshold crossings (residual TCs).\par
FMA, floating microelectrode array (MicroProbes). M1, primary motor cortex. PMd, dorsal premotor cortex.
PMv, ventral premotor cortex. S1, primary somatosensory cortex. TC, threshold crossing.
\end{minipage}
\end{table}
\end{landscape}
\restoregeometry

\newcounter{extendedfigure}
\newcommand{\showED}[4][0.71\textheight]{%
    \clearpage
    \refstepcounter{extendedfigure}\label{edfig:#2}%
    \noindent\begin{minipage}{\textwidth}
    \centering
    \includegraphics[width=\textwidth,height=#1,keepaspectratio]{fig_pdf/ed0#2.pdf}\par
    \vspace{0.7\baselineskip}
    \raggedright\small
    \textbf{Extended Data Fig.~\theextendedfigure\enspace #3.} #4\par
    \end{minipage}\par
}
\showED[0.65\textheight]{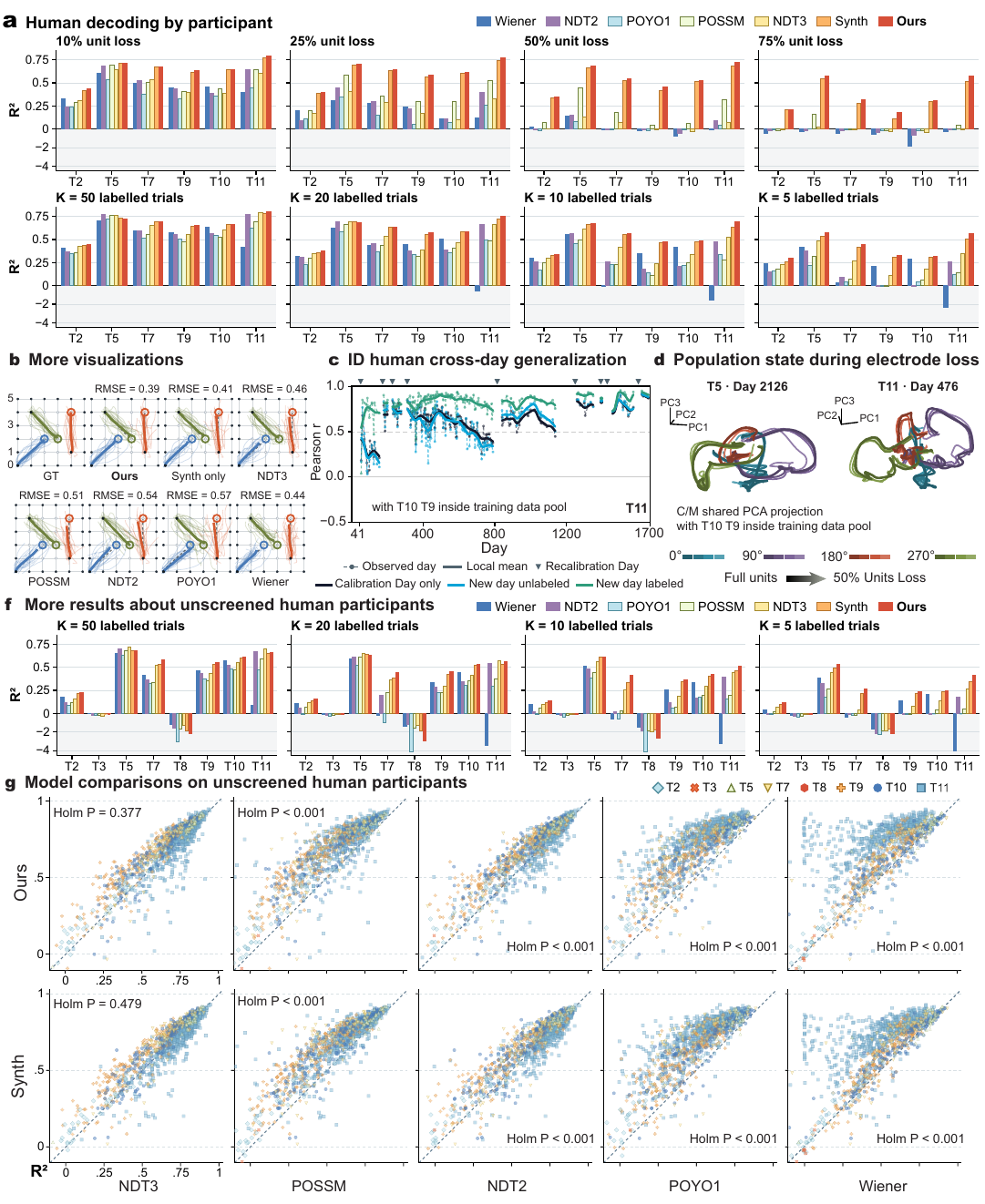}{Human cursor control decoding}{%
\textbf{a}, Mean velocity $R^2$ by participant in the screened cohort. Top, loss of 10--75\% of channels at test after 50 labeled trials (533 conditions). Bottom, four calibration budgets with all channels (531 conditions with complete scores).
\textbf{b}, Cursor paths for 57 grid reaches from 35 sessions in T5, T10 and T11 after 50 labeled trials. Thin lines show individual paths, thick lines show route means and position RMSE is in grid cells.
\textbf{c,d}, Control analyses with T9 and T10 included in pretraining.
\textbf{c}, The three cross-day calibration strategies in Fig.~\ref{fig4}f evaluated on 172 later days in T11.
\textbf{d}, Population states in T5 and T11 projected onto fixed axes from Perich~C and M as up to half the channels were removed.
\textbf{f}, Mean scores without the screen in eight participants (1,206 conditions shared across budgets).
\textbf{g}, All 1,208 paired conditions at $K=50$, including T3 and T8. Symbols identify participants. Each row compares joint (top) or synthetic-only (bottom) pretraining with five baselines. Two-sided paired $t$-tests across conditions include points outside the axes, with Holm correction within each row. The two cohorts overlap.}

\showED[0.66\textheight]{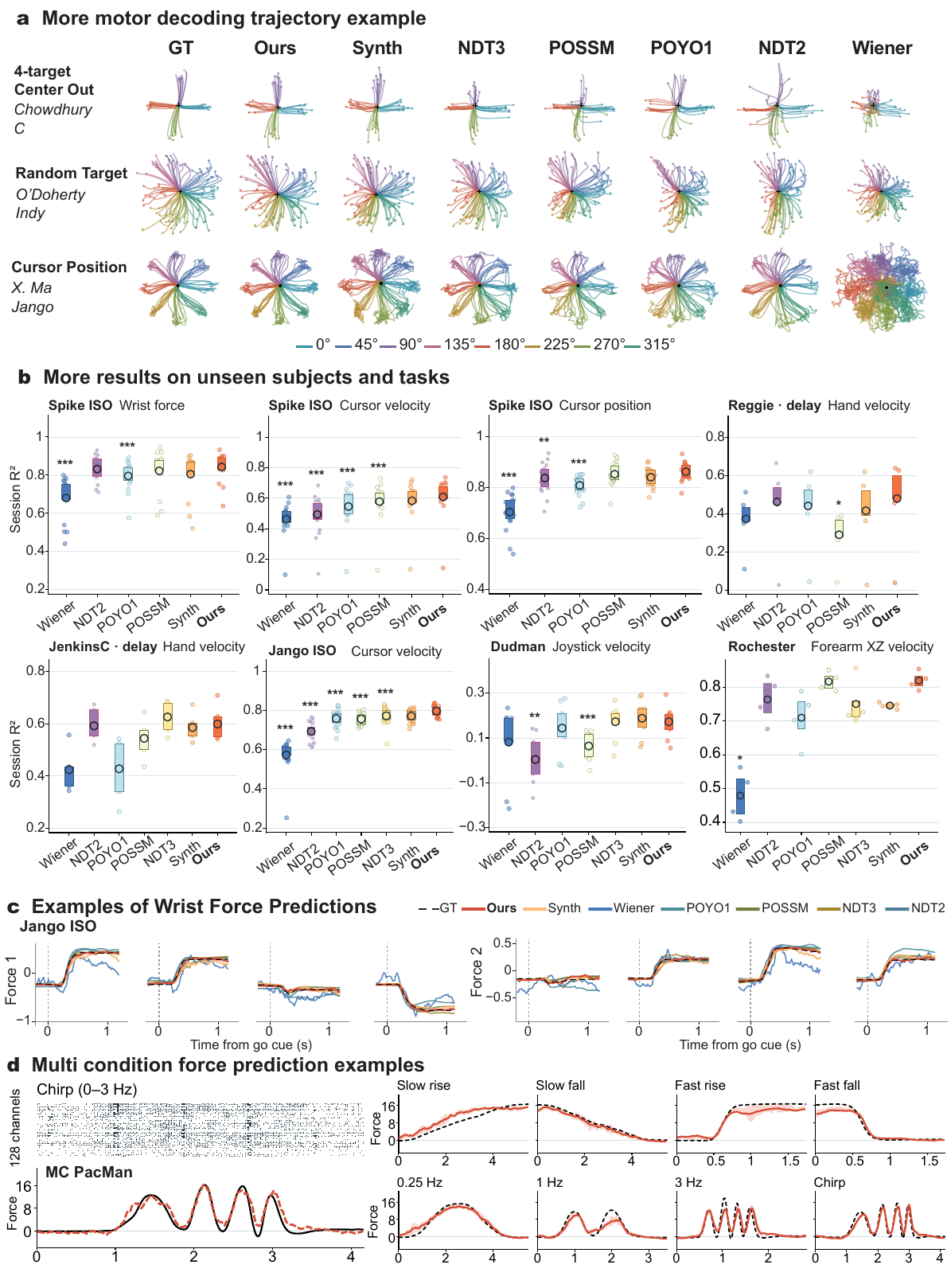}{Decoding kinematics and force across tasks}{%
\textbf{a}, Observed and decoded paths during center-out reaching (Chowdhury~C), random-target reaching (Indy) and isometric cursor control (Jango). The bottom row shows directly decoded position. Colors indicate direction.
\textbf{b}, Recording-level $R^2$ after 50 labeled trials. Spike contributed 17 recordings for wrist force and 18 each for cursor velocity and position. The remaining panels show delayed reaches in Reggie and JenkinsC (seven and five recordings), cursor velocity in Jango (20), joystick velocity in six mice (Dudman, nine) and forearm velocity in two macaques (Rochester, four). Points, bars and tests as in Fig.~\ref{fig3}c.
\textbf{c}, The two components of Jango's measured (dashed) and decoded (colored) wrist force for eight movement directions. Examples in \textbf{a,c} were selected for low PANEA error.
\textbf{d}, Force tracking in MC PacMan with 50 calibration trials. Black, measured force. Red, prediction. Left, spikes on 128 channels and force during a selected trial of increasing frequency. Right, measured and decoded mean force for eight profiles (128 test trials in total). Shading spans the interquartile range of predictions. Time is in seconds and force in arbitrary units.}

\showED{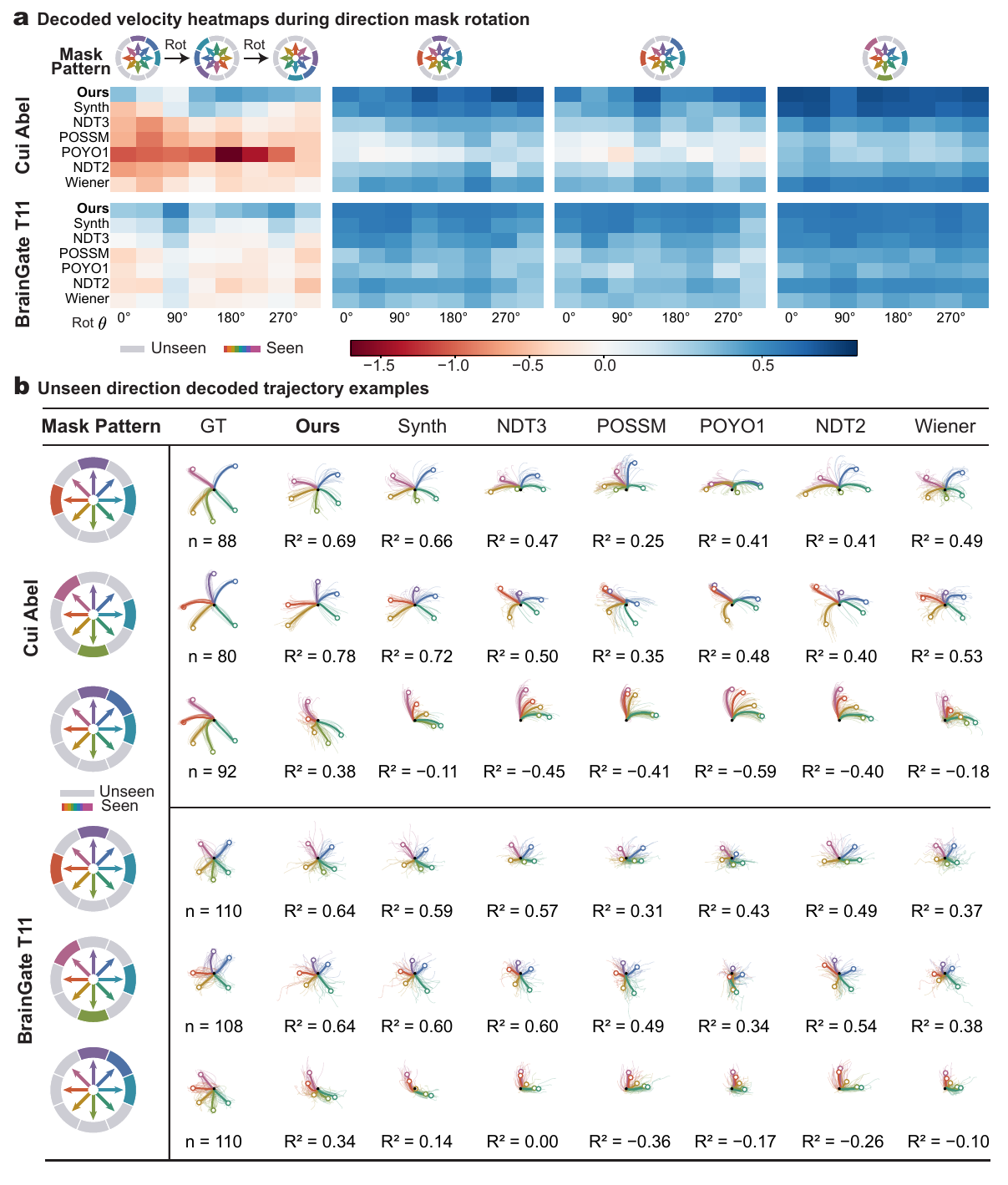}{Decoding reaches to directions omitted from calibration}{%
\textbf{a}, Four arrangements of three calibration targets were rotated in $45^\circ$ steps in Abel (29 May 2024, $K=31$) and T11 (study day 359, $K=50$). Each heatmap cell gives vector $R^2$ for velocity over reaches to the five omitted targets, averaged over two calibration draws. The angle specifies the rotation of the set of calibration targets.
\textbf{b}, Observed and decoded displacements for three arrangements in a second recording from Abel (31 May 2024, $K=43$) and the same T11 recording. Colored sectors indicate calibration targets and gray sectors indicate test targets. Thin lines show individual reaches and thick lines show direction means. Scores are for the first calibration draw. $n$ denotes test reaches.}

\showED{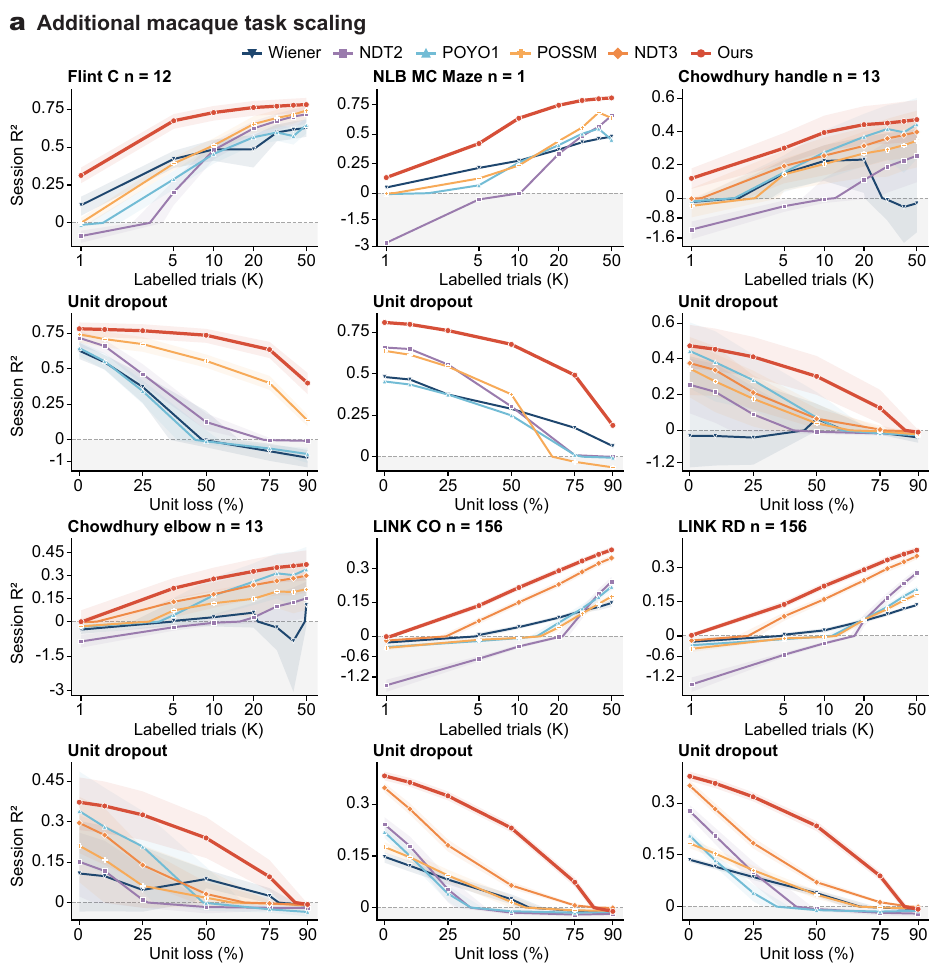}{Calibration size and input loss in six additional macaque comparisons}{%
\textbf{a}, Each pair of rows shows velocity $R^2$ as the number of labeled trials increases from 1 to 50 (upper row) or as 0--90\% of inputs are removed at test after calibration on 50 trials (lower row). The first three pairs are Flint~C, NLB MC Maze and Chowdhury handle velocity. The remaining pairs are Chowdhury elbow velocity and the center-out (CO) and random-target (RD) finger tasks in LINK. The two Chowdhury readouts use the same recordings. Points show means across recordings with finite scores. Shading gives pointwise 95\% bootstrap intervals where more than one recording was available. Negative values are shown on a compressed scale. NDT3 is omitted where pretraining overlap could not be excluded.}

\showED{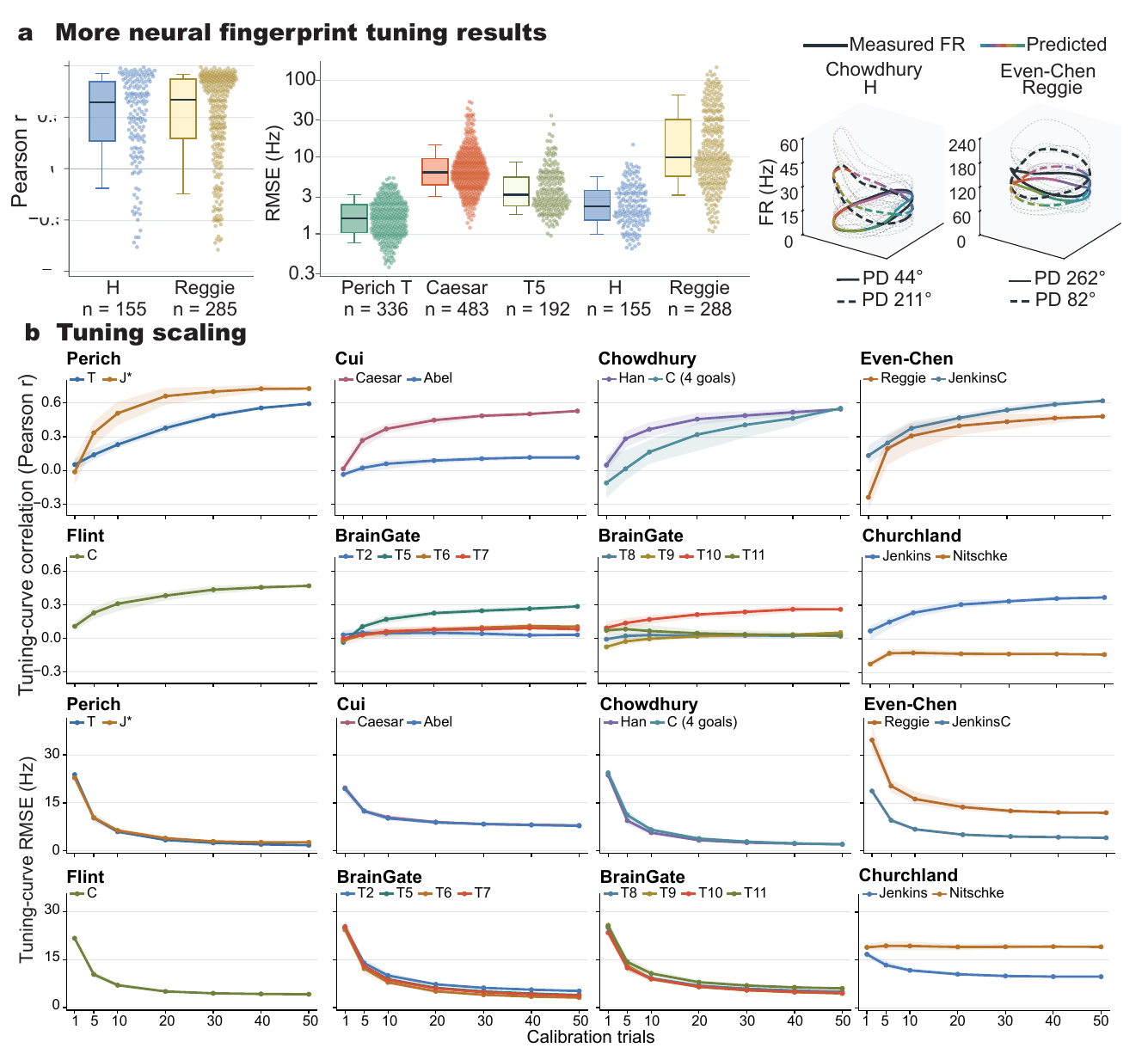}{Directional tuning across individuals and calibration budgets}{%
\textbf{a}, Correlations between predicted and measured tuning curves in Chowdhury~H and Even-Chen~Reggie, firing-rate RMSE for five individuals and examples of opposing preferred directions. Plot conventions as in Fig.~\ref{fig5}a,b. The firing-rate reference includes calibration and query trials. Units with a constant tuning curve contribute to RMSE but lack a defined correlation.
\textbf{b}, Tuning accuracy on held-out trials in 57 recordings from the Perich, Cui, Chowdhury, Even-Chen, Flint, BrainGate and Churchland datasets. For each of 32 permutations of the calibration trials, we applied the fixed probe to signatures estimated from the first $K$ trials. Lines show the mean of the within-individual medians over permutations and bands their 10th--90th percentiles. The eight BrainGate participants shown here were selected separately from the cursor-velocity benchmark.}

\showED{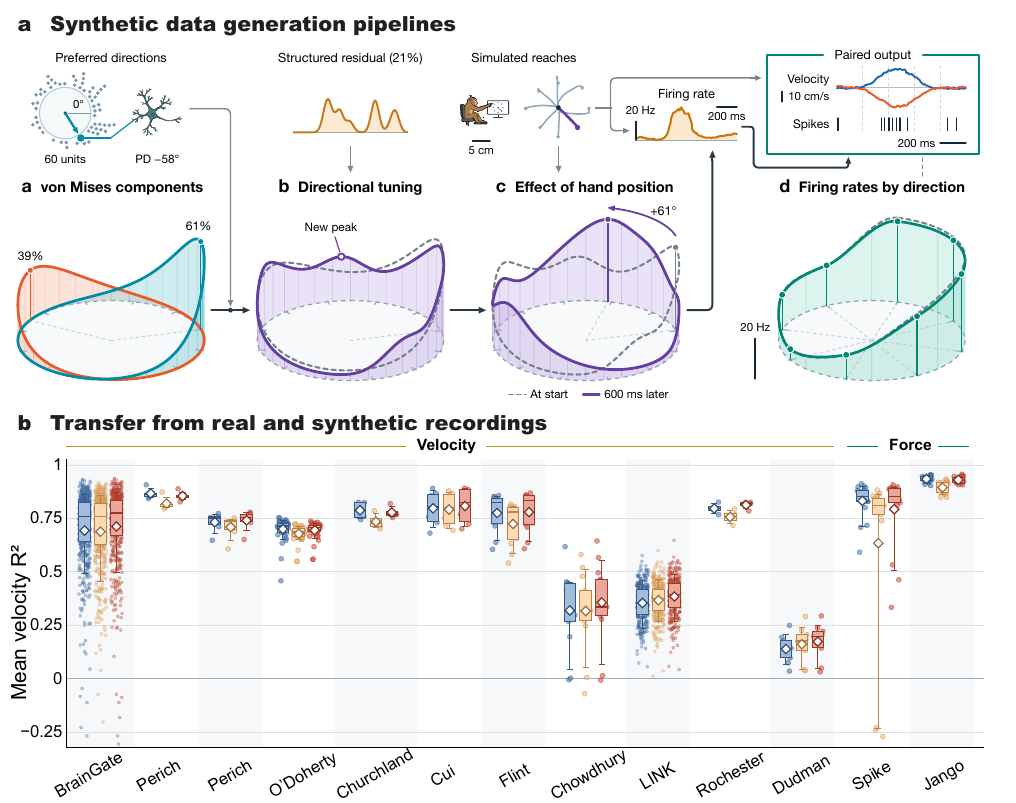}{Transfer from simulated to recorded neural populations}{%
\textbf{a}, Generation of paired spike trains and reaches. The example unit combines two von Mises components with a structured residual. Hand position modifies its directional tuning during the reach. The final curve summarizes firing rates by movement direction.
\textbf{b}, Decoding after pretraining on 115 macaque recordings (blue), 400 simulations (orange) or both (red), with equal training budgets and 50 labeled trials per test recording. The two Perich groups show center-out and random-target reaches, respectively. LINK pools both finger tasks. The first 11 groups show velocity $R^2$ averaged across axes. The last two show vector $R^2$ for wrist force. Points denote recordings and white diamonds denote means. Boxes span the interquartile range, with the median marked by a horizontal line. Means include values outside the plotted range.}

\showED[0.66\textheight]{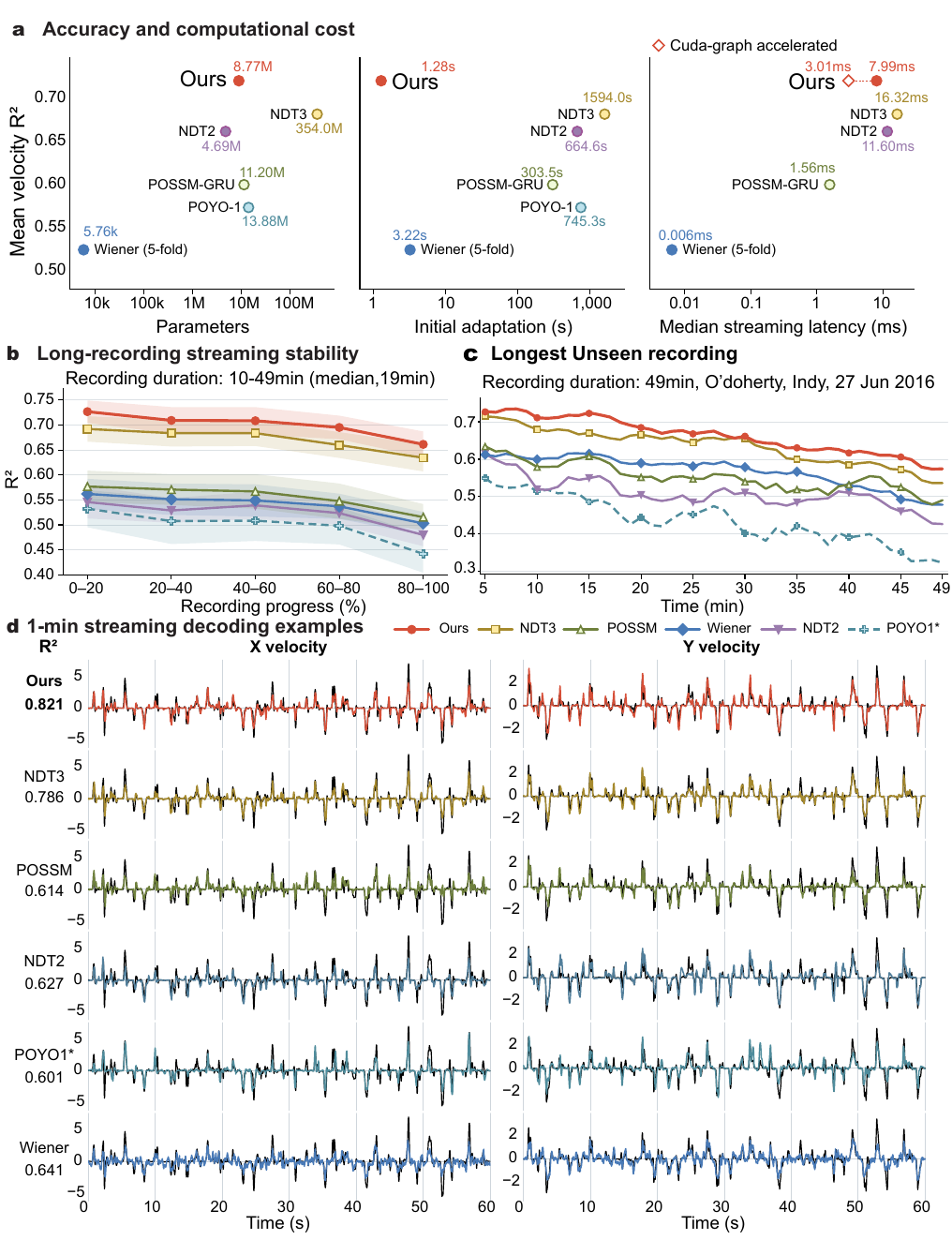}{Computational cost and decoding over time after one calibration}{%
\textbf{a}, Mean cursor-velocity $R^2$ in the 533 conditions in Fig.~\ref{fig3}a versus parameter count, time to calibrate or fit after loading, and median latency per 20-ms bin. Timings are from one T11 recording (192 channels, 50 calibration and 32 query trials). The open diamond marks CUDA graph replay. Non-causal POYO-1 has no streaming latency estimate.
\textbf{b}, Offline replay of nine continuous test segments from Indy, one per recording day (10--49 min each). Each segment was divided into five equal intervals. Lines and shading give the mean and $\pm1$ s.e.m. across days.
\textbf{c}, The longest segment, with $R^2$ computed over the preceding five minutes at one-minute intervals. In \textbf{b,c}, calibration was fixed and query history restarted every 4\,s.
\textbf{d}, Measured (black) and decoded (colored) velocity components in a separate 60-s query on 11 April 2016. We show the minute with the highest PANEA $R^2$ among 37 minutes scored by all six methods. All traces use the same calibration scale. POYO-1* uses non-causal windows.}

\clearpage

\begingroup
\pagestyle{empty}
\raggedbottom
\newgeometry{margin=15mm,bindingoffset=0mm}
\begin{landscape}
\begingroup
\sffamily
\fontsize{10}{11.5}\selectfont
\setlength{\tabcolsep}{3.5pt}
\renewcommand{\arraystretch}{1.04}
\setlength{\parindent}{0pt}
\setlength{\parskip}{0pt}
% The four single-line headers share one full-width background rule.
\newcommand{\SuppOneHeaderBand}{%
  \noalign{\vbox to 0pt{\color{TableOneSection}%
    \hrule width \linewidth height \arraystretch\dimexpr\ht\strutbox+\dp\strutbox\relax
    \vss}\nointerlineskip}}

{\fontsize{13}{15}\selectfont\bfseries \hypertarget{edtable1}{Extended Data Table 1}\par}
\vspace{3pt}{\fontsize{11}{13}\selectfont\bfseries Baseline implementations and experimental settings\par}
\vspace{6pt}{\fontsize{10}{12}\selectfont\bfseries A\quad Source models and pretraining\par}\vspace{3pt}
\noindent\begin{tabularx}{\linewidth}{@{}>{\hsize=0.745\hsize\linewidth=\hsize\raggedright\arraybackslash}X>{\hsize=1.009\hsize\linewidth=\hsize\raggedright\arraybackslash}X>{\hsize=1.009\hsize\linewidth=\hsize\raggedright\arraybackslash}X>{\hsize=1.075\hsize\linewidth=\hsize\raggedright\arraybackslash}X>{\hsize=1.162\hsize\linewidth=\hsize\raggedright\arraybackslash}X@{}}
\toprule
\SuppOneHeaderBand
\textbf{Setting} & \textbf{POYO-1} & \textbf{POSSM-GRU} & \textbf{NDT2} & \textbf{NDT3} \\
\midrule
\textbf{Source of pretrained weights} & Pretrained in-house. & Pretrained in-house. & Pretrained in-house. & Public NDT3 \texttt{big\_350m\_200h} (350M parameters, 200 h). \\
\addlinespace[1.2pt]
\textbf{Pretraining data and split} & 115 sessions. Approximately 95\% of trials per session were used for training and 5\% for validation. & 115 sessions. Approximately 95\% of trials per session were used for training and 5\% for validation. & 115 sessions. Approximately 95\% of trials per session were used for training and 5\% for validation. & 200-h NDT3 pretraining corpus. \\
\addlinespace[1.2pt]
\textbf{Optimizer and learning rate} & SparseLamb, \(4\times10^{-4}\) for 300 epochs, then cosine decay. & SparseLamb, one-cycle cosine schedule (peak rate 0.002). & AdamW, \(5\times10^{-4}\). Linear warm-up (100 epochs for MAE, 50 for joint training) with cosine annealing. & AdamW, peak rate \(10^{-4}\), 50-epoch warm-up and cosine decay. \\
\addlinespace[1.2pt]
\textbf{Effective batch and budget} & 1,400 one-second windows per full batch. 400 epochs. & 256 one-second windows per update. 500 epochs. & 512 chunks per full batch. 708 epochs of MAE and 136 of joint training. & Configured batch target of 16,384. Checkpoint saved at update 8,106. \\
\addlinespace[1.2pt]
\textbf{Checkpoint for fine-tuning} & Epoch 387 (highest mean validation \(R^2\)). & Epoch 476 (highest mean validation \(R^2\)). & MAE epoch 458 (lowest validation reconstruction loss). Joint epoch 102 (highest mean validation velocity \(R^2\)). & Public run jg3skdsx, epoch index 385. \\
\bottomrule
\end{tabularx}\par

\vspace{3pt}{\fontsize{9}{11}\selectfont Real115 comprised 99 Perich (C, M and J), 10 O'Doherty (Loco) and 6 Churchland (Nitschke) sessions. POYO-1 and POSSM-GRU started from random weights. NDT2 pretraining comprised masked autoencoding (MAE, 50\% masking) followed by joint spike reconstruction and velocity decoding (20\% masking). Validation \(R^2\) was averaged over axes within each session, then across sessions.\par}

\vspace{6pt}{\fontsize{10}{12}\selectfont\bfseries B\quad Fine-tuning on target calibration trials\par}\vspace{3pt}
\noindent\begin{tabularx}{\linewidth}{@{}>{\hsize=0.745\hsize\linewidth=\hsize\raggedright\arraybackslash}X>{\hsize=1.009\hsize\linewidth=\hsize\raggedright\arraybackslash}X>{\hsize=1.009\hsize\linewidth=\hsize\raggedright\arraybackslash}X>{\hsize=1.075\hsize\linewidth=\hsize\raggedright\arraybackslash}X>{\hsize=1.162\hsize\linewidth=\hsize\raggedright\arraybackslash}X@{}}
\toprule
\SuppOneHeaderBand
\textbf{Setting} & \textbf{POYO-1} & \textbf{POSSM-GRU} & \textbf{NDT2} & \textbf{NDT3} \\
\midrule
\textbf{Trainable parameters} & New unit and session embeddings, then full-model fine-tuning. & New unit and session embeddings, then full-model fine-tuning. & All parameters, including the kinematic and spike reconstruction readouts. & All retained parameters, including the pretrained kinematic and spike-count heads. \\
\addlinespace[1.2pt]
\textbf{Fine-tuning budget} & 100 unit identification updates, then 400 full-model updates. & 100 epochs for unit identification, then 400 for full-model fine-tuning. & 1,000 epochs. & 1,000 epochs. \\
\addlinespace[1.2pt]
\textbf{Training objective} & Weighted MSE on normalized two-axis velocity. & Weighted MSE on normalized two-axis velocity. & Masked spike-count Poisson NLL and velocity MSE (\(1{:}20\)). Neural-token mask 20\%. & Weighted velocity MSE and spike-count cross-entropy with Poisson-softened targets (\(1{:}1\)). \\
\addlinespace[1.2pt]
\textbf{Optimizer and learning rate} & SparseLamb, constant learning rate \(10^{-4}\), weight decay \(10^{-4}\). & SparseLamb, constant learning rate 0.004, weight decay \(10^{-4}\). & AdamW, constant learning rate \(7\times10^{-5}\), weight decay 0.01, gradient-norm clipping at 1.0. & AdamW (weight decay 0.01). Peak \(10^{-4}\), 20-epoch warm-up from \(10^{-5}\), cosine decay toward \(10^{-6}\). \\
\addlinespace[1.2pt]
\textbf{Batch size} & Up to 128 windows per update and up to four per microbatch. & Up to 128 windows per update and up to four per microbatch. Smaller final batches retained. & All calibration chunks per update, up to eight per microbatch. & Up to 64 chunks per microbatch, accumulating 1--11 microbatches with partial final groups. \\
\bottomrule
\end{tabularx}\par

\newpage

{\fontsize{13}{15}\selectfont\bfseries Extended Data Table 1\par}
\vspace{3pt}{\fontsize{11}{13}\selectfont\bfseries Baseline implementations and experimental settings\par}
\vspace{6pt}{\fontsize{10}{12}\selectfont\bfseries C\quad Neural inputs, inference and scoring\par}\vspace{3pt}
\noindent\begin{tabularx}{\linewidth}{@{}>{\hsize=0.349\hsize\linewidth=\hsize\raggedright\arraybackslash}X>{\hsize=0.899\hsize\linewidth=\hsize\raggedright\arraybackslash}X>{\hsize=1.752\hsize\linewidth=\hsize\raggedright\arraybackslash}X@{}}
\toprule
\SuppOneHeaderBand
\textbf{Method} & \textbf{Neural input} & \textbf{Temporal context for each prediction} \\
\midrule
\textbf{POYO-1} & Time-stamped spike tokens. Binned counts were expanded at their stored timestamps. & Within-trial 1-s windows with a nominal 500-ms step and the final window aligned to trial end. Windows could include later spikes. Overlapping predictions were averaged. \\
\addlinespace[1.2pt]
\textbf{POSSM-GRU} & Spike tokens in consecutive 20-ms chunks. Binned counts were expanded at their stored timestamps. & Up to three recurrent states, including the state at the end of the current chunk. The GRU retained within-trial history and reset at trial onset. \\
\addlinespace[1.2pt]
\textbf{NDT2} & Spike counts in 20-ms bins. & Up to 125 bins (2.5 s), through the end of the current bin. Neural input had to be contiguous from trial onset. \\
\addlinespace[1.2pt]
\textbf{NDT3} & Trial-aligned 20-ms spike counts. Indy units were summed by electrode. & Up to 50 bins (1 s), through the end of the current bin. Neural history was reset only at trial onset or after gaps in neural recording. \\
\addlinespace[1.2pt]
\textbf{Wiener filter} & Spike counts per channel in trial-aligned 20-ms bins. & Spike history ended with the completed current bin. Unavailable history at trial onset was zero-padded after standardization. \\
\bottomrule
\end{tabularx}\par

\vspace{3pt}{\fontsize{9}{11}\selectfont For each recording and readout, all calibration budgets used the same test trials, starting with the 51st eligible trial. All decoders were scored over the same test intervals. Extended Data Table~\hyperlink{edtable2}{2} identifies the NDT3 comparisons omitted because of potential overlap with its pretraining data.\par}

\vspace{6pt}{\fontsize{10}{12}\selectfont\bfseries D\quad Behavioral target normalization and Wiener filter fitting\par}\vspace{3pt}
\noindent\begin{tabularx}{\linewidth}{@{}>{\hsize=0.499\hsize\linewidth=\hsize\raggedright\arraybackslash}X>{\hsize=0.551\hsize\linewidth=\hsize\raggedright\arraybackslash}X>{\hsize=1.950\hsize\linewidth=\hsize\raggedright\arraybackslash}X@{}}
\toprule
\SuppOneHeaderBand
\textbf{Setting} & \textbf{Model(s)} & \textbf{Implementation} \\
\midrule
\multirow[t]{2}{=}{\textbf{Behavioral target normalization}} & POYO-1, POSSM-GRU and NDT2 & Fixed scale factors were chosen based on the preprocessing described in the respective model papers for the same dataset or a comparable velocity measure. Where no applicable reference was available, a root mean square (RMS) scale was estimated from the calibration trials. \\
\cmidrule(l){2-3}
 & NDT3 & For each velocity component, calibration targets were divided by the 99.9th percentile of their absolute values and clipped to \([-1, 1]\). \\
\midrule
\textbf{Filter fitting} & Wiener filter & Velocity targets retained their original units, and intercepts were unpenalized. For \(K \geq 5\), fivefold cross-validation over contiguous blocks of whole calibration trials was used to select the history length (20, 100, 200 or 300 ms) and ridge penalty (\(10^{-4}\) to \(10^{8}\) in tenfold steps under summed squared error). Channels were standardized using only the training trials in each fold. The selected parameter pair maximized the mean axis-specific \(R^2\) computed from pooled out-of-fold predictions. Standardization and fitting were repeated on all \(K\) calibration trials. For \(K = 1\), the history length was fixed at 200 ms and \(\lambda\) at 1 under sample-averaged squared error. \\
\bottomrule
\end{tabularx}\par

\endgroup
\end{landscape}

\begin{landscape}
\begingroup
\sffamily
\setlength{\parindent}{0pt}
\setlength{\parskip}{0pt}
\setlength{\tabcolsep}{1.7pt}
\renewcommand{\arraystretch}{1.30}
{\fontsize{13}{15}\selectfont\bfseries \hypertarget{edtable2}{Extended Data Table 2}\par}
\vspace{3pt}{\fontsize{11}{13}\selectfont\bfseries Velocity and force decoding in macaques and humans with 50 labeled calibration trials per session\par}
\vspace{5pt}
\fontsize{10}{11.5}\selectfont
\noindent\begin{tabular*}{\linewidth}{@{\extracolsep{\fill}}lc*{7}{c}@{}}
\toprule
 & & \multicolumn{5}{c}{\textbf{Baseline decoders}} & \multicolumn{2}{c}{\textbf{PANEA}} \\
\cmidrule(lr){3-7}\cmidrule(l){8-9}
\textbf{Dataset and task or readout} & \textbf{Sessions} & \textbf{Wiener} & \textbf{POYO-1} & \textbf{POSSM-GRU} & \textbf{NDT2} & \textbf{NDT3} & \textbf{Synth} & \textbf{Joint} \\
\midrule
\rowcolor{TableOneSection}[0pt][\tabcolsep]
\multicolumn{9}{@{}l}{\textbf{New animals within pretraining datasets}} \\
\addlinespace[2pt]
Perich T \textperiodcentered{} Center-out reach & 6 & 0.4976 \ensuremath{\pm} 0.0370 & \underline{0.8361 \ensuremath{\pm} 0.0058} & 0.7446 \ensuremath{\pm} 0.0580 & 0.8063 \ensuremath{\pm} 0.0278 & --- & 0.7981 \ensuremath{\pm} 0.0165 & \textbf{0.8624 \ensuremath{\pm} 0.0212} \\
Perich T \textperiodcentered{} Random-target reach & 6 & 0.5397 \ensuremath{\pm} 0.0792 & 0.6548 \ensuremath{\pm} 0.0826 & 0.6755 \ensuremath{\pm} 0.0783 & 0.6204 \ensuremath{\pm} 0.0822 & --- & \underline{0.7011 \ensuremath{\pm} 0.0532} & \textbf{0.7461 \ensuremath{\pm} 0.0500} \\
O'Doherty Indy \textperiodcentered{} Grid & 37 & 0.5524 \ensuremath{\pm} 0.0529 & 0.5299 \ensuremath{\pm} 0.0727 & 0.5912 \ensuremath{\pm} 0.0654 & 0.5775 \ensuremath{\pm} 0.0661 & \underline{0.6951 \ensuremath{\pm} 0.0526} & 0.6757 \ensuremath{\pm} 0.0468 & \textbf{0.7217 \ensuremath{\pm} 0.0441} \\
Churchland Jenkins \textperiodcentered{} Maze & 4 & 0.4797 \ensuremath{\pm} 0.0334 & 0.4805 \ensuremath{\pm} 0.0596 & 0.6782 \ensuremath{\pm} 0.0298 & 0.6403 \ensuremath{\pm} 0.0471 & --- & \underline{0.7123 \ensuremath{\pm} 0.0290} & \textbf{0.7919 \ensuremath{\pm} 0.0352} \\
\addlinespace[4pt]
\rowcolor{TableOneSection}[0pt][\tabcolsep]
\multicolumn{9}{@{}l}{\textbf{Additional macaque datasets and readouts}} \\
\addlinespace[2pt]
NLB MC\_Maze Jenkins \textperiodcentered{} Maze & 1 & 0.4798 & 0.4528 & 0.6372 & 0.6574 & --- & \underline{0.7640} & \textbf{0.8080} \\
Cui \textperiodcentered{} Abel, Caesar \textperiodcentered{} Center-out reach & 6 & 0.7201 \ensuremath{\pm} 0.0648 & 0.6439 \ensuremath{\pm} 0.1614 & 0.7383 \ensuremath{\pm} 0.1222 & 0.6231 \ensuremath{\pm} 0.2069 & 0.7755 \ensuremath{\pm} 0.1016 & \underline{0.8073 \ensuremath{\pm} 0.0696} & \textbf{0.8141 \ensuremath{\pm} 0.0901} \\
Flint C \textperiodcentered{} Center-out reach & 12 & 0.6272 \ensuremath{\pm} 0.1035 & 0.6454 \ensuremath{\pm} 0.0956 & \underline{0.7421 \ensuremath{\pm} 0.0927} & 0.7169 \ensuremath{\pm} 0.1001 & --- & 0.7393 \ensuremath{\pm} 0.0898 & \textbf{0.7813 \ensuremath{\pm} 0.0890} \\
Chowdhury \textperiodcentered{} Handle velocity & 13 & \ensuremath{-}0.2081 \ensuremath{\pm} 2.0633 & 0.4438 \ensuremath{\pm} 0.3674 & 0.3457 \ensuremath{\pm} 0.2879 & 0.2553 \ensuremath{\pm} 0.2955 & 0.3984 \ensuremath{\pm} 0.2598 & \underline{0.4547 \ensuremath{\pm} 0.2338} & \textbf{0.4730 \ensuremath{\pm} 0.2390} \\
Chowdhury \textperiodcentered{} Elbow velocity & 13 & 0.1080 \ensuremath{\pm} 0.5733 & 0.3398 \ensuremath{\pm} 0.3428 & 0.2111 \ensuremath{\pm} 0.2395 & 0.1514 \ensuremath{\pm} 0.2355 & 0.3001 \ensuremath{\pm} 0.2001 & \underline{0.3515 \ensuremath{\pm} 0.1821} & \textbf{0.3724 \ensuremath{\pm} 0.1903} \\
LINK N \textperiodcentered{} Finger movement (CO) & 156 & 0.1477 \ensuremath{\pm} 0.0987 & 0.2193 \ensuremath{\pm} 0.1077 & 0.1763 \ensuremath{\pm} 0.0927 & 0.2420 \ensuremath{\pm} 0.1342 & 0.3469 \ensuremath{\pm} 0.0900 & \underline{0.3561 \ensuremath{\pm} 0.0785} & \textbf{0.3830 \ensuremath{\pm} 0.0827} \\
LINK N \textperiodcentered{} Finger movement (RD) & 156 & 0.1358 \ensuremath{\pm} 0.0427 & 0.2057 \ensuremath{\pm} 0.0822 & 0.1830 \ensuremath{\pm} 0.0824 & 0.2769 \ensuremath{\pm} 0.1111 & \underline{0.3516 \ensuremath{\pm} 0.0874} & 0.3473 \ensuremath{\pm} 0.0763 & \textbf{0.3778 \ensuremath{\pm} 0.0857} \\
D'Aleo \textperiodcentered{} Forearm velocity (XZ) & 4 & 0.4789 \ensuremath{\pm} 0.0747 & 0.7099 \ensuremath{\pm} 0.0802 & \underline{0.8170 \ensuremath{\pm} 0.0283} & 0.7639 \ensuremath{\pm} 0.0700 & 0.7506 \ensuremath{\pm} 0.0715 & 0.7459 \ensuremath{\pm} 0.0097 & \textbf{0.8198 \ensuremath{\pm} 0.0272} \\
Ma \textperiodcentered{} Spike, Jango \textperiodcentered{} Cursor velocity & 38 & 0.5206 \ensuremath{\pm} 0.1072 & 0.6577 \ensuremath{\pm} 0.1410 & 0.6716 \ensuremath{\pm} 0.1258 & 0.5983 \ensuremath{\pm} 0.1375 & --- & \underline{0.6819 \ensuremath{\pm} 0.1287} & \textbf{0.7075 \ensuremath{\pm} 0.1293} \\
Ma \textperiodcentered{} Spike, Jango \textperiodcentered{} Wrist force & 37 & 0.7071 \ensuremath{\pm} 0.0831 & 0.8595 \ensuremath{\pm} 0.0794 & 0.8785 \ensuremath{\pm} 0.0896 & \underline{0.8841 \ensuremath{\pm} 0.0677} & --- & 0.8657 \ensuremath{\pm} 0.0938 & \textbf{0.8976 \ensuremath{\pm} 0.0712} \\
\addlinespace[4pt]
\rowcolor{TableOneSection}[0pt][\tabcolsep]
\multicolumn{9}{@{}l}{\textbf{Cross-species transfer to humans}} \\
\addlinespace[2pt]
Hahn / BrainGate \textperiodcentered{} Cursor control & 533 & 0.5258 \ensuremath{\pm} 0.8972 & 0.5749 \ensuremath{\pm} 0.2335 & 0.6013 \ensuremath{\pm} 0.3055 & 0.6631 \ensuremath{\pm} 0.2394 & 0.6832 \ensuremath{\pm} 0.2490 & \underline{0.7103 \ensuremath{\pm} 0.2522} & \textbf{0.7219 \ensuremath{\pm} 0.2638} \\
\bottomrule
\end{tabular*}\par
\vspace{5pt}{\fontsize{9}{11}\selectfont PANEA was pretrained on 400 synthetic sessions alone (Synth) or with 115 macaque sessions (Joint). Values are mean \(\pm\) sample SD of session-level \(R^2\) scores. Bold and underline indicate the highest and second-highest means in each row, respectively.\par}

\vspace{3pt}{\fontsize{9}{11}\selectfont The isometric wrist task (Ma) included 18 sessions from Spike and 20 from Jango. One Spike session lacked force data. Both Ma readouts used vector \(R^2\), weighting axes by variance. All other rows weighted axes equally. NDT3 was omitted from both Ma rows because only Jango was eligible. Other dashes indicate possible pretraining overlap (Extended Data Table~\hyperlink{edtable1}{1A}).\par}

\vspace{3pt}{\fontsize{9}{11}\selectfont Testing began on the 51st eligible trial. POYO-1 used native behavioral timestamps except for D'Aleo and Ma. All other scores used a 20-ms grid. NLB~MC\_Maze~\cite{churchland2022mcmaze,pei2021neural} and Churchland used Jenkins data from different days. Both Chowdhury rows retain all 13 sessions, including the Wiener score of \(-7.06\) for handle velocity (Appendix~\ref{app:statistics}).\par}

\endgroup
\end{landscape}

\restoregeometry
\endgroup

\clearpage
\begin{appendices}
\renewcommand*{\theHequation}{\thesection.\arabic{equation}}
\section{Supplementary methods}\label{app:methods}

\subsection{Recording cohorts and behavioural readouts}\label{app:cohorts}

\subsubsection*{Macaque recordings}
We pretrained PANEA on recordings from Perich C, M and J, O'Doherty Loco and Churchland Nitschke. We tested transfer within these collections in T, Indy and Jenkins, respectively~\cite{perich2025long,o2017nonhuman,churchland2012neural}. Additional datasets covered reaching in Abel, Caesar and Flint C, handle and elbow movements in Chowdhury, and finger movements in LINK (Table~\ref{tab:datasets}).

In the isometric wrist task, Jango and Spike controlled a cursor by exerting force~\cite{ma2023using}. Jango had contributed reaching data to pretraining as Perich~J. Spike was new to the decoder. For wrist force, we evaluated 20 sessions from Jango (Fig.~\ref{fig3}c) and 17 from Spike (Extended Data Fig.~\ref{edfig:2}b). Extended Data Table~\hyperlink{edtable2}{2} combines both animals for each readout (38 sessions for cursor velocity and 37 for wrist force).

\subsubsection*{BrainGate recording conditions}
Within each participant and recording day, we combined cursor-control blocks that shared a recognized target layout~\cite{hahn2025long,hahn2026dataset}. We kept blocks with unclassified layouts separate. Each condition had its own calibration and test trials. We truncated trajectories at large position jumps and estimated velocity from filtered cursor positions. Because coordinate scales varied, the same threshold could also truncate ordinary movements, particularly in T8.

Of 1,233 conditions with more than 50 eligible trials, 533 passed the Wiener screen described in Methods. These 533 conditions spanned 229 participant-days and included 462 single blocks with unclassified layouts. The screen used the first 50 trials even at smaller calibration budgets. Analyses without this screen excluded T6 because of uncertainty about cursor coordinates. Of the remaining 1,208 conditions, two lacked a defined Wiener score at five trials, leaving 1,206 for comparisons across budgets (Extended Data Fig.~\ref{edfig:1}f). At $K=50$, we included all 1,208 conditions (Extended Data Fig.~\ref{edfig:1}g).

\subsubsection*{Additional tasks}
We also evaluated delayed reaching, forearm motion and mouse joystick control~\cite{even2019structure,d2022cortico,park2022motor}. For forearm motion, we selected the $x$ and $z$ axes after inspecting the $x$ and $y$ data. In MC PacMan~\cite{amematsro2025pacman}, calibration covered eight force profiles. We scored 128 test trials after omitting the first 500\,ms of each. The illustrated increasing-frequency trial had the highest PANEA $R^2$ for that profile.

\subsection{Unit fingerprints and temporal decoding}\label{app:decoder}

\subsubsection*{Calibration and normalisation}
The two coordinates shared a root-mean-square scale estimated from the uncentered calibration labels. At evaluation, velocity retained a zero origin. Other readouts used the calibration mean of each coordinate. We restored predictions to the original units for scoring.

\subsubsection*{Unit fingerprints}
A shared encoder estimated a functional descriptor, or fingerprint, for each neural input. For input $i$, the descriptor summarized how its activity related to movement across the $K$ calibration trials,
\begin{equation}
 F_i = E_\theta\big(\{(X_{k,:,i},\widetilde Y_k)\}_{k=1}^{K}\big),
 \label{eq:fingerprint}
\end{equation}
where $\widetilde Y_k$ denotes the normalized labels. The encoder learned this relationship through movement prediction without explicit tuning labels.

\subsubsection*{Population state}
At each time step, PANEA combined recent activity with the corresponding descriptors and pooled across inputs. This produced a population state that was invariant to a consistent reordering of inputs across calibration and test trials.

\subsubsection*{Calibration memory and query decoding}
PANEA retained the calibration states and their associated labels as a memory shared across test trials. The temporal decoder combined this memory with the history of the ongoing trial. Predictions used only spikes available through the current bin. All learned weights remained fixed.

\subsection{Simulations, pretraining and controls}\label{app:pretraining}

\subsubsection*{Simulating neural populations}
We simulated reaching, tracking and drawing movements. Neural populations varied in directional tuning, response timing and shared activity. Each simulated population supported several readouts, including position, velocity and signals with different temporal dynamics (Extended Data Fig.~\ref{edfig:6}a).

\subsubsection*{Sampling training episodes}
Each training episode paired calibration trials with later query windows from the same recording. We varied the number of examples and the signal to predict. In some episodes, the query included movements in directions omitted from calibration. Target identities guided trial selection and were withheld from the decoder.

\subsubsection*{Augmentation and optimization}
We varied the available neural inputs, firing rates, movement timescales and the spatial and temporal relationship between spikes and labels. We applied the same transformations to calibration and query trials within an episode and minimized prediction error on valid query bins. We monitored performance on selected evaluation recordings without using them for gradient updates.

\subsubsection*{Training controls}
We repeated training with simulated recordings alone (Extended Data Table~\hyperlink{edtable2}{2}). In a separate comparison, we trained one model each on macaque data, simulated data or both, using the same training budget (Extended Data Fig.~\ref{edfig:6}b). Aggregate recording statistics, including those from Perich~T, informed the simulations in this comparison. A further control included human recordings from T9 and T10 and allowed calibration across days (Extended Data Fig.~\ref{edfig:1}c,d).

\subsection{Calibration and baseline adaptation}\label{app:baselines}

For each velocity benchmark, all methods received the first $K$ eligible trials in the same order. Testing began at trial~51 for every budget. Continuous recordings were divided into fixed-duration segments before splitting.

\subsubsection*{Wiener filter}
We fitted a causal linear decoder with ridge regularization. For $K\geq5$, fivefold cross-validation over whole calibration trials selected the history length and penalty. We then refitted the decoder on all $K$ trials. For $K=1$, both settings were fixed in advance. The BrainGate screen used a separate filter.

\subsubsection*{Neural baselines}
We pretrained POYO-1, POSSM-GRU and NDT2 on the macaque recordings and used publicly available pretrained weights for NDT3. We restarted adaptation for each recording and budget (Extended Data Table~\hyperlink{edtable1}{1}). We omitted NDT3 where we could not rule out pretraining overlap. POYO-1 used overlapping non-causal windows. Across the seven calibration budgets, we scored POYO-1 at native behavioral timestamps and the other methods on the 20-ms grid within the same evaluation intervals.

\subsection{Scores, statistical comparisons and uncertainty}\label{app:statistics}

\subsubsection*{Recording scores}
We pooled valid test bins within each recording, including zero velocities. The nine velocity benchmarks used the arithmetic mean of the two coordinate-specific $R^2$ scores. For the isometric wrist task, held-out directions and instructed-delay reaches, we used vector $R^2$, which weights each coordinate by its variance.

\subsubsection*{Task and dataset comparisons}
For Fig.~\ref{fig1}c,d, we identified the external baseline with the highest mean score for each task, calibration budget and input fraction. We paired decoders by recording condition for two-sided $t$-tests and applied Holm correction across external baselines within each comparison group.

The Chowdhury Wiener plot in Fig.~\ref{fig2}b excludes one extreme negative score under a post hoc rule. Including that recording changes the adjusted $P$ value from $1.15\times10^{-4}$ to 0.452. Extended Data Table~\hyperlink{edtable2}{2} includes all 13 recordings.

\subsubsection*{Human comparisons}
We averaged scores across recording conditions in Fig.~\ref{fig3}a and Extended Data Table~\hyperlink{edtable2}{2}. For Fig.~\ref{fig4}a,b, we first averaged scores within each participant and then across participants.

As a sensitivity analysis, we averaged paired differences within each participant and gave participants equal weight. With 50 labeled trials in the screened cohort, the mean difference in $R^2$ (PANEA minus NDT3) was 0.033 across six participants (Holm-adjusted $P=0.209$). With ten labels and no screen, the difference was 0.100 across 1,206 conditions and $-0.006$ across eight participants. Seven participants had higher mean scores with PANEA. T8 contributed only three conditions and had a mean difference of $-0.692$.

\subsubsection*{Calibration curves and input loss}
For each curve in Fig.~\ref{fig4}a, we required finite scores of at least $-3$ at all seven budgets. We simulated input loss by removing progressively larger subsets of units or channels from the test trials while retaining the original calibration. For Fig.~\ref{fig4}a,b, we estimated pointwise 95\% intervals by resampling recordings for macaques and participants for BrainGate.

\subsection{Trajectory examples and reach direction during calibration}\label{app:trajectories}

\subsubsection*{Reconstructing paths}
We integrated decoded velocities from a common starting position for all methods. For Fig.~\ref{fig2}c and the reaching examples in Extended Data Fig.~\ref{edfig:2}a, we selected trials with low PANEA position error within each direction. This selection favors PANEA.

For Fig.~\ref{fig3}b, we used a separate pool of Wiener-screened grid recordings from T5, T6 and T11. Of 60 candidate reaches, we retained the 54 whose measured paths stayed within 0.70 grid cells of the line segment joining the start and target grid centers. We translated paths with the same displacement to a common origin and averaged trial-level position errors over the displayed reaches. Extended Data Fig.~\ref{edfig:1}b shows a separate selection from T5, T10 and T11.

\subsubsection*{Fixed test reaches}
In each of 38 recordings, we reserved four reaches per direction for testing. We compared random samples of four or eight calibration trials with samples covering selected directions. All strategies used the same 32 test reaches. We averaged scores over repeated draws and expressed each mean relative to that recording's mean with 50 randomly selected calibration trials (Fig.~\ref{fig1}e).

\subsubsection*{Testing omitted targets}
We calibrated on three targets and tested all eligible reaches to the remaining five. Rotating four target arrangements through eight orientations changed both the calibration and test directions (Extended Data Fig.~\ref{edfig:3}). The fixed test set in Fig.~\ref{fig1}e allowed us to examine calibration coverage independently.

\subsection{Updating calibration with predicted labels}\label{app:updates}

\subsubsection*{Within recordings}
We supplied measured velocities for the first $K$ of 50 calibration trials. Each decoder predicted velocities for the remaining trials. PANEA added those predictions and spikes to its context. We repeated baseline adaptation from pretrained weights using the expanded set. We compared both conditions on the same 1,595 subsequent trials and weighted the six individuals equally.

\subsubsection*{Across recording days}
We grouped days with compatible electrode mappings in Jango, Spike and T11. On each later day we compared the original calibration, the same calibration extended with 50 trials labeled by the decoder, and 50 trials with measured labels from that day. All three conditions used identical subsequent test trials. We restarted from the original calibration each day and averaged day-level scores within each individual.

\subsection{Directional tuning and population states}\label{app:representations}

\subsubsection*{Measuring directional tuning}
We grouped time bins near movement onset by the direction of instantaneous velocity. For each unit, we estimated firing rates in eight directions from the spike count and the time spent moving in each direction.

\subsubsection*{Predicting firing rates from fingerprints}
We fitted a ridge regression on fingerprints and measured firing rates from Perich~C and M, selecting the penalty by cross-validation across recordings. We applied the same probe to other individuals and compared tuning curves using Pearson's $r$ and root-mean-square error. The illustrative groups in Fig.~\ref{fig5}b were selected for opposing directional preferences.

\subsubsection*{Variance explained by population and temporal states}
We applied principal component analysis separately to the two states in six recordings from Abel and Caesar. We used the same random samples of trials for both states and averaged cumulative variance curves within each animal before averaging across animals.

\subsubsection*{Projections across individuals}
We fitted separate axes for the population and temporal states using direction-averaged trajectories from Perich~C and M. We projected held-out trials from these animals and trials from other individuals onto the same axes (Fig.~\ref{fig5}c).

\subsubsection*{Distances between states after input loss}
In Abel, Caesar, T5 and T11, we calculated pairwise Euclidean distances between population states before and after input removal. We compared corresponding distances in the original state space using Pearson's correlation, separately for single trials and direction averages (Fig.~\ref{fig4}e).

\subsection{Changing the labels paired with fixed neural activity}\label{app:labels}

\subsubsection*{Switching between cursor velocity and wrist force}
We paired the same spikes from 50 calibration trials with either cursor velocity or wrist force and decoded identical test spikes under both calibrations. Within each recording, we correlated each prediction with each measured signal and averaged Pearson's $r$ across coordinates. We chose examples in which the measured signals differed and both were well predicted (Fig.~\ref{fig5}f).

\subsubsection*{Rotating the calibration velocities}
We rotated the calibration velocities while keeping all spikes fixed. We estimated the rotation that best aligned the original velocity predictions with those obtained after each label rotation. We report the mean absolute angular error relative to the imposed rotation. We also examined population trajectories on fixed axes (Fig.~\ref{fig5}d,e).

\subsubsection*{Shifting the calibration labels in time}
We shifted calibration velocities relative to spikes within each trial. We kept the same neural time bins at all offsets and scored both calibrations against the same shifted target. For display, we aligned speed traces to the measured peak. We estimated uncertainty by resampling recordings within each macaque (Fig.~\ref{fig5}g).

\subsection{Computational cost and sustained decoding}\label{app:replay}

\subsubsection*{Calibration time and latency}
We timed the first calibration or fit on a T11 recording with the model and data already loaded. In a separate set of 24 recordings, we timed three calibrations per recording after warm-up and reported the median of the recording medians. Neural decoders ran on NVIDIA H100 GPUs. We fitted the Wiener filter on a GPU and applied it on a CPU.

For causal decoders, we measured the time from sending one input bin to receiving the prediction on the host. We report CUDA graph replay separately for PANEA. Timings exclude signal acquisition and feedback.

\subsubsection*{Replay of continuous recordings}
Nine Indy recordings provided at least ten continuous minutes of test data after calibration. During offline replay, we reset the query history every four seconds and retained the original calibration. POYO-1 used non-causal windows throughout. We divided each segment into fifths and reported the mean and standard error across days. For the longest segment, we also calculated scores in overlapping five-minute windows.

Extended Data Fig.~\ref{edfig:7}d shows a separate replay with one-minute queries. We selected the minute with the highest PANEA $R^2$ among 37 minutes with predictions from all six methods.

\end{appendices}
\end{document}